\documentclass[twocolumn,showkeys,floatfix,aps,prd,10pt]{revtex4-2}
\usepackage{graphicx,epstopdf}
\graphicspath{{Python-sekilleri/}}
\usepackage[T1]{fontenc}
\usepackage{lmodern}
\usepackage[dvipsnames,x11names]{xcolor}
\usepackage[colorlinks=true,linkcolor=Magenta!80!black,citecolor=Magenta!70!black,urlcolor=Magenta!80!black]{hyperref}
\usepackage[sort&compress]{natbib}
\usepackage{amsmath}
\usepackage{amssymb}
\usepackage{amsfonts}
\usepackage{mathtools}
\usepackage{multirow}
\usepackage{orcidlink}
\usepackage{booktabs}
\usepackage{float}

\def\xslash{x\!\!\!\slash }
\def\kslash{k\!\!\!\slash }
\def\pslash{p\!\!\!\slash }
\newcommand{\Pcn}{P_{\psi}^{N}(4312)}
\newcommand{\Pc}{P_{\psi}^{N}(4312)^+}

\newcommand{\Pcs}{P_{\psi s}^{\Lambda}(4338)^0}

\begin{document}

\title{Charge form factors and radii of the \texorpdfstring{$P_{\psi}^{N}(4312)^+$}{Pc(4312)+} and \texorpdfstring{$P_{\psi s}^{\Lambda}(4338)^0$}{Pcs(4338)0} pentaquarks}

\author{Ula\c{s}~\"{O}zdem\orcidlink{0000-0002-1907-2894}}%
\email[]{ulasozdem@aydin.edu.tr }
\affiliation{ Health Services Vocational School of Higher Education, Istanbul Aydin University, Sefakoy-Kucukcekmece, 34295 Istanbul,
T\"{u}rkiye}

\begin{abstract}
We study the charge form factors and the charge radii of the hidden-charm pentaquark candidates $\Pc$ and $\Pcs$ with the help of three-point QCD sum rules. Each state is described by diquark--diquark--antiquark currents and by a meson--baryon current with $J^P=1/2^-$, and the operator product expansion is computed up to dimension thirteen at leading order. The positive-parity contributions are removed by a parity projection, and the mass and the current coupling are eliminated by taking the ratio of the three-point and two-point sum rules. The charge form factor is decomposed into the contributions of the quark lines with unit charges, and the line radii are extracted from dipole fits in which the charge of each line is fixed at $Q^2=0$. Results are given only for the currents whose mass and form-factor sum rules both satisfy the pole-dominance and convergence criteria. We obtain $\langle r^2\rangle \simeq 0.06$--$0.08~\mathrm{fm}^2$ for the charm quark and antiquark lines and $\langle r^2\rangle \simeq 0.54$--$0.94~\mathrm{fm}^2$ for the light-quark lines. For the $\Pc$ state, we obtain $\langle r^2\rangle = 0.89^{+0.24}_{-0.13}$, $0.64^{+0.24}_{-0.07}$ and $0.57^{+0.25}_{-0.07}~\mathrm{fm}^2$ for two diquark--diquark--antiquark currents and for the meson--baryon current, respectively, which are of the same order as the charge radius of the proton. For the neutral $\Pcs$ state, the contributions of the light quarks largely cancel, and we obtain $\langle r^2\rangle = 0.02^{+0.08}_{-0.06}$, $0.10^{+0.04}_{-0.02}$ and $0.09^{+0.07}_{-0.02}~\mathrm{fm}^2$ for the same types of currents. Within the uncertainties, the obtained radii do not distinguish between compact and molecular configurations of the states.
\end{abstract}

\maketitle

\section{Introduction}\label{intro}

The observation of the $X(3872)$ by the Belle Collaboration~\cite{Belle:2003nnu} was the starting point of the study of hadrons that cannot be accommodated in the conventional quark model. Hadrons with five valence quarks were observed by the LHCb Collaboration in 2015, when two structures, $P_{\psi}^{N}(4380)^+$ and $P_{\psi}^{N}(4450)^+$, were reported in the $J/\psi p$ invariant mass spectrum of the $\Lambda_b^0 \to J/\psi K^- p$ decay~\cite{LHCb:2015yax}. With a larger data sample, the structure at $4450$~MeV was resolved into the two narrow states $P_{\psi}^{N}(4440)^+$ and $P_{\psi}^{N}(4457)^+$, and a new narrow state, $\Pc$, was observed~\cite{LHCb:2019kea}. The hidden-charm pentaquark candidates with strangeness were observed in the $J/\psi\Lambda$ invariant mass spectrum, first the $P_{\psi s}^{\Lambda}(4459)^0$ state in the $\Xi_b^- \to J/\psi \Lambda K^-$ decay~\cite{LHCb:2020jpq} and then the $\Pcs$ state in the $B^- \to J/\psi \Lambda \bar p$ decay~\cite{LHCb:2022ogu}. In addition, evidence for a structure in the $J/\psi p$ and $J/\psi \bar p$ systems of the $B_s^0 \to J/\psi p \bar p$ decay has been reported~\cite{LHCb:2021chn}, and these states have been searched for in the $\Upsilon(1S,2S)$ inclusive decays at Belle~\cite{Belle:2025pey}. The experimental status and the theoretical interpretations of these and other exotic hadrons can be found in the reviews~\cite{Nielsen:2009uh, Esposito:2014rxa, Chen:2016qju, Esposito:2016noz, Lebed:2016hpi, Guo:2017jvc, Olsen:2017bmm, Ali:2017jda, Liu:2019zoy, Brambilla:2019esw, Agaev:2020zad, Yang:2020atz, Dong:2021juy, Dong:2021bvy, Chen:2022asf, Meng:2022ozq, Liu:2024uxn, Wang:2025sic}.

In the present study, we consider the $\Pc$ and $\Pcs$ states. The mass and the width of the $\Pc$ state are $4311.9 \pm 0.7^{+6.8}_{-0.6}$~MeV and $9.8 \pm 2.7^{+3.7}_{-4.5}$~MeV~\cite{LHCb:2019kea}, which places it just below the $\Sigma_c^+\bar D^0$ threshold, and its spin and parity have not been determined. Its minimal quark content is $uudc\bar c$. The proximity of the $\Pc$ state to the $\Sigma_c\bar D$ threshold has led to its interpretation as a $\Sigma_c\bar D$ molecule~\cite{Chen:2019asm, Liu:2019tjn, He:2019ify, Xiao:2019aya, Meng:2019ilv}, while it has also been described as a compact diquark--diquark--antiquark state~\cite{Ali:2019npk}. Its mass has also been obtained with QCD sum rules~\cite{Wang:2019got, Azizi:2020ogm, Wang:2025qtm}. The mass and the width of the $\Pcs$ state are $4338.2 \pm 0.7 \pm 0.4$~MeV and $7.0 \pm 1.2 \pm 1.3$~MeV, its spin is determined to be $1/2$, negative parity is preferred and positive parity is excluded at $90\%$ confidence level~\cite{LHCb:2022ogu}. Its minimal quark content is $udsc\bar c$, and it lies close to the $\Xi_c^+ D^-$ threshold at $4.337$~GeV. Therefore, it has been interpreted as a $\Xi_c\bar D$ molecule~\cite{Wang:2022mxy, Yan:2022wuz, Wang:2022neq}, and its mass has also been obtained with diquark--diquark--antiquark currents in QCD sum rules~\cite{Wang:2025fqh}.

Since the masses of these states can be reproduced both in the molecular and in the compact pictures, other observables are needed to obtain more information on their internal structure. The electromagnetic properties of hadrons are such observables, since they are related to the distribution of the charge and the magnetization inside the hadron. For the hidden-charm pentaquarks, the electromagnetic properties have been studied mostly through their magnetic moments~\cite{Wang:2016dzu, Ortiz-Pacheco:2018ccl, Xu:2020flp, Li:2021ryu, Gao:2021hmv, Ozdem:2022kei, Wang:2022tib, Wang:2022nqs, Guo:2023fih, Wang:2023iox, Ozdem:2024jty, Li:2024wxr, Li:2024jlq, Mutuk:2024ach, Ozdem:2025fks, Ozdem:2026gmn, Ozdem:2026obf}. The charge radius requires the explicit $Q^2$ dependence of the charge form factor. Recently, the electromagnetic form factors of the $\Sigma_c^{(*)}\bar D^{(*)}$ molecular pentaquarks, including the $\Pcn$ state, have been calculated in a coupled-channel unitary approach~\cite{Ponkhuha:2026pmk}. In QCD sum rules, the $Q^2$ dependence of a form factor is obtained from a three-point correlation function with an insertion of the electromagnetic current. The three-point QCD sum rules, which are an extension of the QCD sum rule method~\cite{Shifman:1978bx, Shifman:1978by}, were used first for the pion form factor at intermediate momentum transfers~\cite{Ioffe:1982ia, Nesterenko:1982gc, Ioffe:1982qb}, and the same approach can be applied to multiquark states. To our knowledge, the charge form factors of the $\Pc$ and $\Pcs$ states have not been calculated with QCD sum rules so far.

In this study, we calculate the charge form factors and the charge radii of the $\Pc$ and $\Pcs$ states with the help of three-point QCD sum rules. Our analysis is based on four elements. First, we compute the operator product expansion (OPE) up to dimension thirteen with the same operators as in the mass sum rule, we remove the contributions of the positive-parity states with a parity projection, and we eliminate the mass and the current coupling of the state by taking the ratio of the three-point and two-point sum rules. Second, we decompose the charge form factor into the contributions of the quark lines with unit charges, and we extract the radii from dipole fits in which the charge of each line is fixed at $Q^2=0$. The radii of the states follow from the line radii and the quark charges. Third, we determine the working regions of the mass and form-factor sum rules with the same criteria for all currents, and we give results only for the currents for which both sum rules satisfy these criteria. Fourth, every state is described by diquark--diquark--antiquark currents and by a meson--baryon current, and we discuss the dependence of the results on the interpolating current.

The article is structured as follows. In Sec.~\ref{formalism}, we present the interpolating currents and derive the sum rules for the charge form factors. In Sec.~\ref{numerical}, the numerical analysis is carried out, the line form factors and the charge radii are presented, and the dependence on the interpolating current is discussed. Sec.~\ref{sum} is reserved for our concluding remarks. The uncertainty budget of the radii is given in Appendix~\ref{app:budget}, and the form factors of the quark lines obtained from the sum rules are given in Appendix~\ref{app:ff}.

\section{Formalism}\label{formalism}

\subsection{Interpolating currents and correlation functions}\label{subsec:currents}

For the $\Pc$ state we use the diquark--diquark--antiquark currents with $J^P=1/2^-$~\cite{Ozdem:2026gmn, Wang:2025qtm} and the isospin-$1/2$ $\Sigma_c\bar D$ meson--baryon current~\cite{Ozdem:2024jty},
\begin{widetext}
\begin{align}
J_{1}(x)&= \varepsilon^{abc}\varepsilon^{ade} \varepsilon^{bfg}\big[ u^T_d(x) C \gamma_5 d_e(x) \big] \big[ u^T_f(x) C \gamma_5 c_g(x)\big] C \bar{c}^{T}_{c}(x), \label{curJ1}\\
J_{2}(x)&= \varepsilon^{abc}\varepsilon^{ade} \varepsilon^{bfg}\big[ u^T_d(x) C \gamma_5 d_e(x) \big] \big[ u^T_f(x) C \gamma_\mu c_g(x)\big] \gamma_5 \gamma^\mu C \bar{c}^{T}_{c}(x), \label{curJ2}\\
J_{3}(x)&=\frac{\varepsilon^{abc}\varepsilon^{ade} \varepsilon^{bfg}}{\sqrt{2}} \Big\{ \big[ u^T_d(x) C \gamma_\mu u_e(x) \big] \big[ d^T_f(x) C \gamma_5 c_g(x)\big] - \big[ u^T_d(x) C \gamma_\mu d_e(x) \big] \big[ u^T_f(x) C \gamma_5 c_g(x)\big] \Big\} \gamma_5 \gamma^\mu C \bar{c}^{T}_{c}(x), \label{curJ3}\\
J_{4}(x)&=\frac{\varepsilon^{abc}\varepsilon^{ade} \varepsilon^{bfg}}{\sqrt{2}} \Big\{ \big[ u^T_d(x) C \gamma_\mu u_e(x) \big] \big[ d^T_f(x) C \gamma^\mu c_g(x)\big] - \big[ u^T_d(x) C \gamma_\mu d_e(x) \big] \big[ u^T_f(x) C \gamma^\mu c_g(x)\big] \Big\} C \bar{c}^{T}_{c}(x), \label{curJ4}\\
J_{M}(x) &= \frac{1}{\sqrt3}\big[\bar c_d(x) i\gamma_5 u_d(x)\big]\big[\varepsilon^{abc} u^T_a(x) C\gamma_\alpha d_b(x)\, \gamma^\alpha\gamma_5 c_c(x)\big] - \sqrt{\frac{2}{3}}\big[\bar c_d(x) i\gamma_5 d_d(x)\big]\big[\varepsilon^{abc} u^T_a(x) C\gamma_\alpha u_b(x)\, \gamma^\alpha\gamma_5 c_c(x)\big],
\label{curPcM}
\end{align}
\end{widetext}
where $a,b,\ldots$ are color indices and $C$ is the charge conjugation matrix. For the $\Pcs$ state we use the currents~\cite{Ozdem:2026obf, Wang:2025fqh} and the isospin-$0$ $\Xi_c\bar D$ current~\cite{Ozdem:2022kei},
\begin{widetext}
\begin{align}
J_{1}(x)&= \varepsilon^{abc}\varepsilon^{ade} \varepsilon^{bfg}\big[ u^T_d(x) C \gamma_5 d_e(x) \big] \big[ s^T_f(x) C \gamma_5 c_g(x)\big] C \bar{c}^{T}_{c}(x), \label{curS1}\\
J_{2}(x)&= \varepsilon^{abc}\varepsilon^{ade} \varepsilon^{bfg}\big[ u^T_d(x) C \gamma_5 d_e(x) \big] \big[ s^T_f(x) C \gamma_\mu c_g(x)\big] \gamma_5 \gamma^\mu C \bar{c}^{T}_{c}(x), \label{curS2}\\
J_{3}(x)&=\frac{\varepsilon^{abc}\varepsilon^{ade} \varepsilon^{bfg}}{\sqrt{2}} \Big\{ \big[ u^T_d(x) C \gamma_\mu s_e(x) \big] \big[ d^T_f(x) C \gamma_5 c_g(x)\big] - \big[ d^T_d(x) C \gamma_\mu s_e(x) \big] \big[ u^T_f(x) C \gamma_5 c_g(x)\big] \Big\} \gamma_5 \gamma^\mu C \bar{c}^{T}_{c}(x), \label{curS3}\\
J_{4}(x)&=\frac{\varepsilon^{abc}\varepsilon^{ade} \varepsilon^{bfg}}{\sqrt{2}} \Big\{ \big[ u^T_d(x) C \gamma_\mu s_e(x) \big] \big[ d^T_f(x) C \gamma^\mu c_g(x)\big] - \big[ d^T_d(x) C \gamma_\mu s_e(x) \big] \big[ u^T_f(x) C \gamma^\mu c_g(x)\big] \Big\} C \bar{c}^{T}_{c}(x), \label{curS4}\\
J_{M}(x) &= \frac{1}{\sqrt2}\big[\bar c_d(x) i\gamma_5 u_d(x)\big]\big[\varepsilon^{abc} d^T_a(x) C\gamma_5 s_b(x)\, c_c(x)\big] - \frac{1}{\sqrt2}\big[\bar c_d(x) i\gamma_5 d_d(x)\big]\big[\varepsilon^{abc} u^T_a(x) C\gamma_5 s_b(x)\, c_c(x)\big].
\label{curPcsM}
\end{align}
\end{widetext}
In $J_1$ and $J_2$, the light quarks form a scalar $[ud]$ diquark, and the heavy diquark contains the third light quark and the charm quark, which is $u$ for the $\Pc$ state and $s$ for the $\Pcs$ state. In $J_3$ and $J_4$, an axial-vector light diquark is combined with a scalar or axial-vector heavy diquark, and all the currents of the $\Pcs$ state are antisymmetric under the exchange $u \leftrightarrow d$, which corresponds to isospin zero. In the following, the currents are denoted by $J_1$--$J_4$ (diquark--diquark--antiquark) and $J_M$ (meson--baryon) for both states.

The mass and the current coupling of the state are determined from the two-point correlation function
\begin{align}
\Pi(p) &= i\int d^4x\, e^{ip\cdot x}\,\langle 0|\mathcal{T}\{J(x)\bar J(0)\}|0\rangle \nonumber\\
&= \pslash\,\Pi_1(p^2) + \Pi_0(p^2),
\label{corr2}
\end{align}
and the charge form factors are obtained from the three-point correlation function
\begin{align}
\Pi_{\mu}(p,p') &= i^2\int d^4x\, d^4y\, e^{ip'\cdot x - iq\cdot y} \nonumber\\
&\times\langle 0|\mathcal{T}\{J(x)\,j_\mu^{em}(y)\,\bar J(0)\}|0\rangle,
\label{corr3}
\end{align}
where $j_\mu^{em}(y) = \sum_f e_f \bar q_f(y)\gamma_\mu q_f(y)$ is the electromagnetic current, $e_f$ is the electric charge of the quark $f$, $q=p'-p$ is the momentum of the photon and $Q^2=-q^2$.

\subsection{Hadronic side and parity projection}\label{subsec:had}

All the currents in Eqs.~(\ref{curJ1})--(\ref{curPcsM}) transform under parity as $J \to -\gamma_0 J$. Therefore, they couple to the negative-parity states through
\begin{align}
\langle 0|J(0)|P^-(p,s)\rangle = \lambda\, u(p,s),
\label{couplingm}
\end{align}
and to the positive-parity states through $\lambda_+\gamma_5 u(p,s)$, where $\lambda$ and $\lambda_+$ are the current couplings. Isolating these states, the hadronic side of the two-point function reads
\begin{align}
\Pi^{\mathrm{Had}}(p) = \lambda^2\,\frac{\pslash + m}{m^2-p^2} + \lambda_+^2\,\frac{\pslash - m_+}{m_+^2-p^2} + \cdots,
\label{had2}
\end{align}
where $m$ and $m_+$ are the masses of the negative- and positive-parity states. Following Ref.~\cite{Jido:1996ia}, we combine the spectral densities $\rho_1(s)$ and $\rho_0(s)$ of the two structures in Eq.~(\ref{corr2}) as
\begin{align}
\rho_P(s) = \sqrt{s}\,\rho_1(s) + \rho_0(s),
\label{proj2}
\end{align}
which gives $2m\lambda^2\delta(s-m^2)$ for the negative-parity state, while the contribution of the positive-parity state vanishes.

In the three-point function, the electromagnetic vertex of the negative-parity state is
\begin{align}
\langle P^-(p',s')|j_\mu^{em}(0)|P^-(p,s)\rangle &= \bar u(p',s')\Big[F_1(Q^2)\gamma_\mu \nonumber\\
&+ F_2(Q^2)\,\frac{i\sigma_{\mu\nu}q^\nu}{2m}\Big]u(p,s),
\label{vertex}
\end{align}
and the electric and magnetic Sachs form factors are
\begin{align}
G_E = F_1 - \tau F_2, \qquad G_M = F_1 + F_2,
\label{sachs}
\end{align}
with $\tau = Q^2/(4m^2)$. The charge form factor $G_E(0)$ is equal to the electric charge of the state in units of the proton charge. On both sides of the sum rule, the three-point function is written in terms of the twelve Lorentz structures
\begin{align}
\Pi_\mu(p,p') &= \sum_{X}\Big[\pslash'X_\mu\pslash\,\Pi_A^X + \pslash'X_\mu\,\Pi_B^X \nonumber\\
&+ X_\mu\pslash\,\Pi_C^X + X_\mu\,\Pi_D^X\Big],
\label{struct12}
\end{align}
where $X_\mu = \gamma_\mu$, $p_\mu$ and $p'_\mu$, and every invariant function is written in the double dispersion form
\begin{align}
\Pi_K^X(p^2,p'^2,Q^2) = \int ds\int ds'\,\frac{\rho_K^X(s,s',Q^2)}{(s-p^2)(s'-p'^2)},
\label{dispersion}
\end{align}
with $K=A,B,C,D$. The generalization of Eq.~(\ref{proj2}) to the two variables $s$ and $s'$ is
\begin{align}
P_X(s,s',Q^2) = \sqrt{s s'}\,\rho_A^X + \sqrt{s'}\,\rho_B^X + \sqrt{s}\,\rho_C^X + \rho_D^X .
\label{proj3}
\end{align}
For the pole term of the negative-parity state, the projected spectral densities are
\begin{align}
P_\gamma &= 4m^2\lambda^2\,G_M(Q^2)\,\delta(s-m^2)\,\delta(s'-m^2), \nonumber\\
P_p &= P_{p'} = -2m\lambda^2\,F_2(Q^2)\,\delta(s-m^2)\,\delta(s'-m^2),
\label{poleproj}
\end{align}
where $P_\gamma$, $P_p$ and $P_{p'}$ correspond to $X_\mu=\gamma_\mu$, $p_\mu$ and $p'_\mu$, respectively. The contributions of the positive-parity state and of the transitions between the negative- and positive-parity states vanish in Eq.~(\ref{proj3}), and the projection does not require the knowledge of $m_+$.

\subsection{QCD side}\label{subsec:qcd}

On the QCD side, the correlation functions are calculated with the help of the OPE. After the Wick contractions, the correlation functions are expressed through the light- and heavy-quark propagators. For the light quarks we use~\cite{Wang:2025sic}
\begin{align}
S_{ij}(x) &= \frac{i\delta_{ij}\xslash}{2\pi^2x^4} - \frac{\delta_{ij}m_q}{4\pi^2x^2} - \frac{\delta_{ij}\langle\bar qq\rangle}{12} + \frac{i\delta_{ij}\xslash m_q\langle\bar qq\rangle}{48} \nonumber\\
&- \frac{\delta_{ij}x^2\langle\bar qg_s\sigma Gq\rangle}{192} + \frac{i\delta_{ij}x^2\xslash m_q\langle\bar qg_s\sigma Gq\rangle}{1152} \nonumber\\
&- \frac{ig_sG^a_{\alpha\beta}t^a_{ij}}{32\pi^2x^2}\big(\xslash\sigma^{\alpha\beta}+\sigma^{\alpha\beta}\xslash\big) \nonumber\\
&- \frac{\delta_{ij}x^4\langle\bar qq\rangle\langle g_s^2G^2\rangle}{27648} - \frac{1}{8}\langle\bar q_j\sigma^{\mu\nu}q_i\rangle\sigma_{\mu\nu} + \cdots,
\label{lightprop}
\end{align}
with $m_u=m_d=0$, and the terms linear in $m_s$ are kept for the strange quark. For the charm quark we use~\cite{Wang:2025sic}
\begin{align}
S_{ij}(x) &= \frac{i}{(2\pi)^4}\int d^4k\, e^{-ik\cdot x}\bigg\{\frac{\delta_{ij}}{\kslash-m_c} \nonumber\\
&- \frac{g_sG^n_{\alpha\beta}t^n_{ij}}{4}\,\frac{\sigma^{\alpha\beta}(\kslash+m_c)+(\kslash+m_c)\sigma^{\alpha\beta}}{(k^2-m_c^2)^2} \nonumber\\
&- \frac{g_s^2(t^at^b)_{ij}G^a_{\alpha\beta}G^b_{\mu\nu}}{4(k^2-m_c^2)^5} \nonumber\\
&\times\big(f^{\alpha\beta\mu\nu}+f^{\alpha\mu\beta\nu}+f^{\alpha\mu\nu\beta}\big) + \cdots\bigg\},
\label{heavyprop}
\end{align}
where
\begin{align}
f^{\alpha\beta\mu\nu} &= (\kslash+m_c)\gamma^\alpha(\kslash+m_c)\gamma^\beta(\kslash+m_c) \nonumber\\
&\times\gamma^\mu(\kslash+m_c)\gamma^\nu(\kslash+m_c).
\end{align}
The free part of Eq.~(\ref{heavyprop}) is used in coordinate space in the form
\begin{align}
S_c^{\mathrm{free}}(x) = \frac{m_c^2}{4\pi^2}\Bigg[\frac{K_1\big(m_c\sqrt{-x^2}\big)}{\sqrt{-x^2}} + i\,\frac{\xslash\, K_2\big(m_c\sqrt{-x^2}\big)}{\big(\sqrt{-x^2}\big)^2}\Bigg],
\end{align}
where $K_n(z)$ are the modified Bessel functions of the second kind. The OPE is truncated at dimension thirteen, which includes the terms proportional to $\langle\bar qq\rangle^3\langle g_s^2G^2\rangle$ and $\langle\bar qq\rangle\langle\bar qg_s\sigma Gq\rangle^2$. The condensates of the four-quark and higher operators are factorized, the strange-quark condensates are written as $\langle\bar ss\rangle = \kappa\langle\bar qq\rangle$ and $\langle\bar sg_s\sigma Gs\rangle = m_0^2\langle\bar ss\rangle$, and the same set of operators is used in the two-point and three-point functions. We consider only the contractions in which no quark--antiquark pair is contracted within one current. Therefore, the annihilation of the $c\bar c$ pair inside the state is not included.

We obtain the three-point function from the same contractions, in which the photon is attached in turn to each quark line. This means that the propagator of the line $f$ is replaced by
\begin{align}
S_f(x) \;\longrightarrow\; S_f(x-y)\,\gamma_\mu\, S_f(y),
\label{insertion}
\end{align}
with the corresponding ordering of the arguments for the antiquark line. On the line to which the photon is attached, we keep the free propagation, with the terms linear in $m_s$ for the strange quark, and the interaction with the gluon field. The terms in which this line carries a quark condensate depend only on one of the variables $p^2$ and $p'^2$, and they vanish after the double Borel transformation. Therefore, the quark condensates enter through the other lines. The gluon fields are treated in the Fock--Schwinger gauge, and the propagator between the points $x$ and $y$ contains the corresponding connection factor to second order in the gluon field. After the Wick rotation, the integrals over $x$ and $y$ are carried out with the help of the Schwinger representation of the propagators, and the coefficients of the twelve structures in Eq.~(\ref{struct12}) are written in the double dispersion form of Eq.~(\ref{dispersion}).

\subsection{Sum rules}\label{subsec:sr}

The QCD and hadronic sides are matched, the double Borel transformation with respect to $-p^2$ and $-p'^2$ is applied, and the contributions of the higher states and the continuum are subtracted with the help of the quark--hadron duality. Since the initial and final states are the same, we set the two Borel parameters equal, $M_1^2=M_2^2=M^2$. In this case, the Borel weight depends only on the variable $\sigma = s+s'$, and the continuum is subtracted in the triangular region $\sigma\geq S_0$. With the projected spectral densities of Eq.~(\ref{proj3}), we obtain
\begin{align}
4m^2\lambda^2\,G_M(Q^2)\,e^{-2m^2/M^2} &= \mathcal{B}_3^{(\gamma)}, \nonumber\\
-2m\lambda^2\,F_2(Q^2)\,e^{-2m^2/M^2} &= \mathcal{B}_3^{(p)} = \mathcal{B}_3^{(p')},
\label{sr3}
\end{align}
where
\begin{align}
\mathcal{B}_3^{(X)}(M^2,Q^2,S_0) &= \iint_{s+s'<S_0} ds\, ds'\, e^{-(s+s')/M^2} \nonumber\\
&\times P_X^{\mathrm{QCD}}(s,s',Q^2).
\label{b3}
\end{align}
The two-point sum rules obtained from Eq.~(\ref{proj2}) read
\begin{align}
2m\lambda^2\, e^{-m^2/T^2} &= \int^{s_0} ds\, \rho_P(s)\, e^{-s/T^2} \equiv \mathcal{B}_2(T^2,s_0), \nonumber\\
2m^2\lambda^2\, e^{-m^2/T^2} &= \int^{s_0} ds\, \sqrt{s}\,\rho_P(s)\, e^{-s/T^2} \equiv \mathcal{B}'_2(T^2,s_0),
\label{sr2}
\end{align}
where $T^2$ is the Borel parameter and $s_0$ is the continuum threshold of the two-point function. The mass of the state is obtained from the derivative of the first relation with respect to $-1/T^2$,
\begin{align}
m^2 = \frac{\int^{s_0} ds\, s\,\rho_P(s)\, e^{-s/T^2}}{\int^{s_0} ds\, \rho_P(s)\, e^{-s/T^2}}.
\label{masssr}
\end{align}
For $T^2 = M^2/2$, the exponential factors on the hadronic sides of Eqs.~(\ref{sr3}) and (\ref{sr2}) are equal. Therefore, the ratios of the two sum rules give the form factors without any dependence on $\lambda$,
\begin{align}
G_M &= \frac{\mathcal{B}_3^{(\gamma)}(M^2,Q^2,S_0)}{2\,\mathcal{B}'_2(M^2/2,s_0)}, \nonumber\\
F_2 &= -\frac{\mathcal{B}_3^{(p)}(M^2,Q^2,S_0)+\mathcal{B}_3^{(p')}(M^2,Q^2,S_0)}{2\,\mathcal{B}_2(M^2/2,s_0)}, \nonumber\\
G_E &= G_M - (1+\tau)\,F_2, \qquad S_0 = 2s_0 .
\label{ratioG}
\end{align}
The mass $m$, which enters the factor $\tau$, is taken from Eq.~(\ref{masssr}) at $T^2=M^2/2$ and the same $s_0$. The relation $S_0=2s_0$ follows from the Ward identity. At $Q^2=0$, the perturbative double spectral density of a quark line is proportional to $\delta(s-s')$, and with $S_0=2s_0$ the three-point integral in Eq.~(\ref{ratioG}) becomes equal to the two-point one. As a result, the perturbative part of the charge form factor of each line is normalized to the charge of the line.

\subsection{Line form factors and the charge radii of the states}\label{subsec:decomp}

Since the QCD side is linear in the quark charges, the charge form factor of each state can be written as a sum over the quark lines to which the photon is attached. We define the form factors $F_f(Q^2)$ of the lines with unit charges, which are obtained from Eq.~(\ref{ratioG}) with the photon attached only to the line $f$. For the $\Pc$ state, $F_u$ is the average of the form factors of the two $u$-quark lines, and the anticharm line is taken with the opposite sign. With these definitions, charge conservation requires $F_f(0)=1$ for every line. The charge form factors of the two states are
\begin{align}
G_E^{P_\psi^N} &= \tfrac{4}{3}F_u - \tfrac{1}{3}F_d + \tfrac{2}{3}\big(F_c - F_{\bar c}\big), \nonumber\\
G_E^{P_{\psi s}^\Lambda} &= \tfrac{2}{3}F_u - \tfrac{1}{3}F_d - \tfrac{1}{3}F_s + \tfrac{2}{3}\big(F_c - F_{\bar c}\big),
\label{states}
\end{align}
where all form factors are functions of $Q^2$ and the line form factors are those of the corresponding current. For the $\Pc$ state, the light quarks carry the same charges as in the proton, and the charm quark--antiquark pair is neutral. Since all the currents of the $\Pcs$ state are antisymmetric under $u \leftrightarrow d$, the relation $F_u = F_d \equiv F_q$ holds in the isospin limit, and the charge form factor of this state becomes
\begin{align}
G_E^{P_{\psi s}^\Lambda} = \tfrac{1}{3}\big(F_q - F_s\big) + \tfrac{2}{3}\big(F_c - F_{\bar c}\big),
\label{statePcs}
\end{align}
which vanishes at $Q^2=0$. The radius of the line $f$ is $\langle r_f^2\rangle = -6\,dF_f/dQ^2|_{Q^2=0}$, and the charge radius of the state is defined as $\langle r^2\rangle = -6\,dG_E/dQ^2|_{Q^2=0}$, which for the charged state is equal to the usual definition with $G_E(0)=1$. From Eqs.~(\ref{states}) and (\ref{statePcs}) we get
\begin{align}
\langle r^2\rangle_{P_\psi^N} &= \tfrac{4}{3}\langle r_u^2\rangle - \tfrac{1}{3}\langle r_d^2\rangle + \tfrac{2}{3}\big(\langle r_c^2\rangle - \langle r_{\bar c}^2\rangle\big), \nonumber\\
\langle r^2\rangle_{P_{\psi s}^\Lambda} &= \tfrac{1}{3}\big(\langle r_q^2\rangle - \langle r_s^2\rangle\big) + \tfrac{2}{3}\big(\langle r_c^2\rangle - \langle r_{\bar c}^2\rangle\big).
\label{stateradii}
\end{align}
For the neutral $\Pcs$ state, $\langle r^2\rangle$ is the second moment of a charge distribution which contains charges of both signs, and its sign is determined by the difference of the line radii. In both states, the charm quark and the charm antiquark contribute through the difference $\langle r_c^2\rangle - \langle r_{\bar c}^2\rangle$, which vanishes when the two heavy lines have the same distribution.

\section{Numerical analysis}\label{numerical}

\subsection{Input parameters and mass sum rules}\label{subsec:mass}

The input parameters that we use in the numerical calculations are $m_c = 1.2730 \pm 0.0046$~GeV and $m_s = 93.5 \pm 0.8$~MeV~\cite{ParticleDataGroup:2024cfk}, $\langle \bar{q}q\rangle = (-0.255 \pm 0.008)^3$~GeV$^3$, $\langle \bar{s}s\rangle = (0.8 \pm 0.1)\,\langle \bar{q}q\rangle$ and $\langle \bar{q}g_s\sigma Gq\rangle = m_0^2\,\langle \bar{q}q\rangle$ with $m_0^2 = 0.8 \pm 0.1$~GeV$^2$~\cite{Ioffe:2005ym}, and $\langle g_s^2 G^2\rangle = 0.80 \pm 0.04$~GeV$^4$~\cite{Narison:2018nbv}. The quark masses are the $\overline{\mathrm{MS}}$ masses $\bar m_c(\bar m_c)$ and $\bar m_s(2~\mathrm{GeV})$, and the same input parameters are used in the two-point and three-point sum rules.

The sum rules contain two auxiliary parameters, the Borel parameter and the continuum threshold. According to the philosophy of the method, the physical quantities should be independent of these parameters in a working region, which is determined by the pole contribution (PC) and the convergence of the OPE (CVG). We require
\begin{align}
\mathrm{PC} = \frac{\mathcal{B}(s_0)}{\mathcal{B}(\infty)} \geq 40\%, \qquad
\mathrm{CVG} = \frac{\big|\mathcal{B}^{\mathrm{Dim}13}(s_0)\big|}{\mathcal{B}(s_0)} \leq 5\%,
\label{criteria}
\end{align}
where $\mathcal{B}^{\mathrm{Dim}13}$ is the contribution of the highest dimension retained in the OPE. The lower limit of $40\%$ for the PC is used because the perturbative spectral density of a five-quark current increases as $s^5$, and a pole contribution of $50\%$ is difficult to reach together with the convergence of the OPE in multiquark channels. The continuum threshold is chosen as $\sqrt{s_0}=4.9 \pm 0.1$~GeV for all currents. The central value lies about $0.6$~GeV above the experimental masses of the two states~\cite{LHCb:2019kea, LHCb:2022ogu}, which is of the order of the energy gap to the first radial excitation usually assumed in QCD sum rules. We use the same value for the two states, so that the three-point analyses are carried out with the same duality interval.

Before the three-point analysis, we analyze the mass sum rule of Eq.~(\ref{masssr}) for all currents. For the current $J_2$ of the $\Pc$ state, the criteria of Eq.~(\ref{criteria}) cannot be satisfied simultaneously in the mass sum rule. For the currents $J_2$ and $J_4$ of both states, the criteria cannot be satisfied simultaneously in the three-point sum rule, which is discussed in Sec.~\ref{subsec:window}. Since the aim of the present study is the charge radius, we give results only for the currents $J_1$, $J_3$ and $J_M$, for which both sum rules satisfy the criteria. The working regions and the obtained results of the mass sum rules are given in Table~\ref{tab:mass}. The masses obtained with the currents $J_3$ and $J_M$ are consistent with the experimental values within the uncertainties, and the masses obtained with the current $J_1$ are about $0.1$~GeV above them, which is of the size of the uncertainties. In the following analysis, the mass and the current coupling cancel in the ratios of Eq.~(\ref{ratioG}), and the mass enters only through the factor $\tau$.

\begin{table*}[htb!]
\centering
\addtolength{\tabcolsep}{3pt}
\caption{Working regions and results of the mass sum rules, and the working regions of the three-point sum rules, at $\sqrt{s_0}=4.9$~GeV. At the ends of the $T^2$ windows, the PC is $40\%$ (upper end) and the CVG is $5\%$ (lower end). The working regions of the three-point sum rules are determined at $Q^2=1~\mathrm{GeV}^2$ as discussed in Sec.~\ref{subsec:window}. The experimental masses $m^{\mathrm{exp}}$ are taken from Refs.~\cite{LHCb:2019kea, LHCb:2022ogu}.}
\label{tab:mass}
\renewcommand{\arraystretch}{1.4}
\begin{tabular}{llccccc}
\hline\hline
State & Current & $T^2$ (GeV$^2$) & $m$ (GeV) & $m^{\mathrm{exp}}$ (GeV) & $\lambda$ ($10^{-3}$~GeV$^6$) & $M^2$ (GeV$^2$) \\
\hline\hline
\multirow{3}{*}{$\Pc$} & $J_1$ & $2.56$--$3.21$ & $4.42^{+0.11}_{-0.10}$ & \multirow{3}{*}{$4.3119 \pm 0.0007^{+0.0068}_{-0.0006}$} & $0.91^{+0.14}_{-0.12}$ & $4.95$--$5.54$ \\
 & $J_3$ & $2.45$--$3.31$ & $4.33^{+0.09}_{-0.08}$ & & $1.88^{+0.27}_{-0.25}$ & $5.05$--$5.71$ \\
 & $J_M$ & $1.95$--$3.43$ & $4.25^{+0.12}_{-0.08}$ & & $1.82^{+0.33}_{-0.23}$ & $4.12$--$5.93$ \\
\hline
\multirow{3}{*}{$\Pcs$} & $J_1$ & $2.51$--$3.22$ & $4.42^{+0.10}_{-0.09}$ & \multirow{3}{*}{$4.3382 \pm 0.0007 \pm 0.0004$} & $0.92^{+0.14}_{-0.12}$ & $4.84$--$5.57$ \\
 & $J_3$ & $2.40$--$3.28$ & $4.35^{+0.09}_{-0.08}$ & & $1.54^{+0.23}_{-0.20}$ & $4.94$--$5.66$ \\
 & $J_M$ & $2.01$--$3.46$ & $4.27^{+0.11}_{-0.09}$ & & $0.86^{+0.15}_{-0.13}$ & $4.04$--$6.00$ \\
\hline\hline
\end{tabular}
\end{table*}

\begin{figure*}[htb!]
\centering
\includegraphics[width=\textwidth]{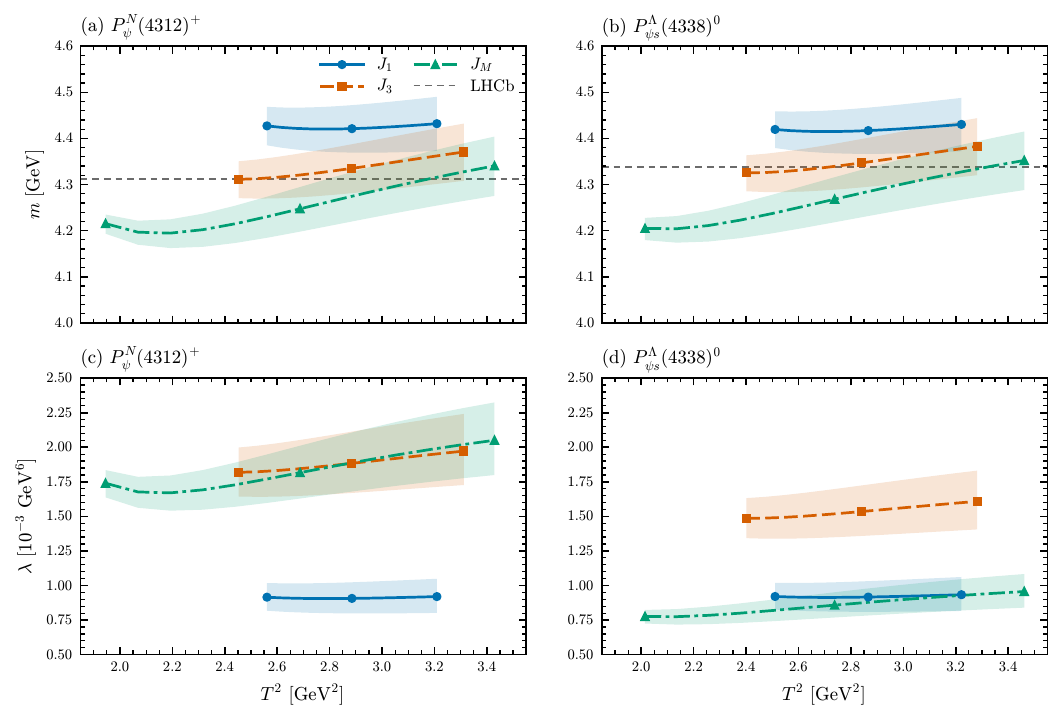}
\caption{The masses (a, b) and the current couplings (c, d) of the $\Pc$ and $\Pcs$ states as functions of $T^2$ in the working regions of the mass sum rules. The curves correspond to $\sqrt{s_0}=4.9$~GeV, the bands show the variation between $\sqrt{s_0}=4.8$ and $5.0$~GeV, and the dashed horizontal lines are the experimental masses~\cite{LHCb:2019kea, LHCb:2022ogu}.}
\label{fig:mass}
\end{figure*}

In Fig.~\ref{fig:mass}, we show the dependence of the masses and the current couplings on $T^2$ in the working regions for $\sqrt{s_0}=4.8$, $4.9$ and $5.0$~GeV. For the currents $J_1$ and $J_3$, the masses change by less than $0.06$~GeV in the working regions, and for the meson--baryon currents, whose working regions are wider, they change by about $0.15$~GeV. A change of $\sqrt{s_0}$ by $\pm 0.1$~GeV shifts the masses by about $\pm 0.05$~GeV and the current couplings by $10$--$13\%$. These variations are included in the uncertainties given in Table~\ref{tab:mass}.

\subsection{Working region of the three-point sum rules}\label{subsec:window}

The working region of the three-point sum rules is determined with the criteria of Eq.~(\ref{criteria}) at the reference point $Q^2=1~\mathrm{GeV}^2$, and the obtained region is used at all values of $Q^2$. The continuum threshold is $S_0 = 2s_0$ with $\sqrt{s_0}=4.9 \pm 0.1$~GeV, as in the mass sum rule. The criteria are applied to the numerator of $G_E$ in Eq.~(\ref{ratioG}), in which the two-point functions are kept at their values at $s_0$. They cannot be applied to the charge form factors of the states in Eq.~(\ref{states}) directly. For the $\Pcs$ state the charge form factor vanishes at $Q^2=0$, and in both states the contributions of the charm quark and the charm antiquark cancel to a large extent. In such cases, the PC of the charge-weighted sum does not measure the dominance of the pole term in the individual contributions. For this reason, we apply the criteria to the sum of the contributions of the five quark lines, each taken with unit charge. This sum does not depend on the quark charges, and the same criterion is used for the two states and for all currents.

\begin{figure}[htb!]
\centering
\includegraphics[width=\columnwidth]{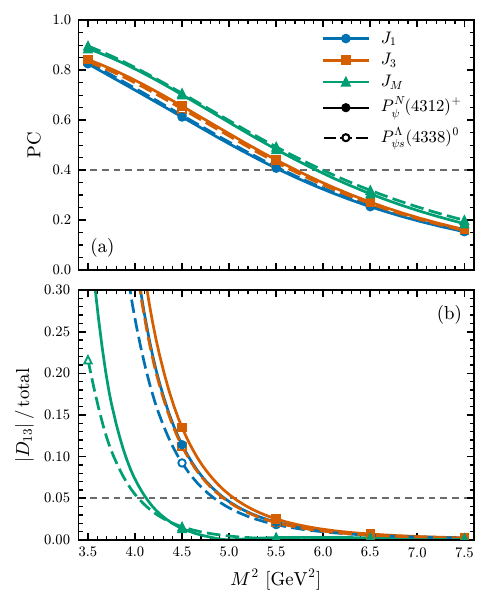}
\caption{The PC (a) and the CVG (b) of the three-point sum rule at $Q^2=1~\mathrm{GeV}^2$ as functions of $M^2$, for the sum of the five quark lines with unit charges and $\sqrt{s_0}=4.9$~GeV. The solid and dashed curves correspond to the $\Pc$ and $\Pcs$ states, respectively, and the dashed horizontal lines show the limits of $40\%$ and $5\%$.}
\label{fig:window}
\end{figure}

In Fig.~\ref{fig:window}, we show the PC and the CVG of this sum as functions of $M^2$ for the six currents. The PC criterion gives the upper limit of $M^2$, and the convergence criterion gives the lower one. The obtained working regions are given in Table~\ref{tab:mass}, and the corresponding values of $T^2=M^2/2$ lie within or close to the working regions of the mass sum rules. For the currents $J_2$ and $J_4$ of both states, the PC of this sum falls below $40\%$ before the CVG reaches $5\%$, and these currents do not have a working region. The heavy lines give the larger part of this sum, and the PC of the light lines alone is smaller. As a result, the radii of the light lines are more sensitive to the continuum threshold than those of the heavy lines, which can be seen from the uncertainty budget given in Appendix~\ref{app:budget}.

\subsection{Line form factors}\label{subsec:ff}

The form factors of the quark lines obtained for the three currents of the $\Pc$ and $\Pcs$ states are shown in Figs.~\ref{fig:ffPc} and \ref{fig:ffPcs}, respectively, and their values are given in Appendix~\ref{app:ff}. For the heavy lines, the sum rule satisfies the normalization $F_c(0)=F_{\bar c}(0)=1$ within a few percent at the center of the working region, and the form factors decrease slowly with $Q^2$. For the light lines, the sum rule is not applicable at small $Q^2$. This is a known feature of the three-point sum rules with light quarks, since at small momentum transfers the photon can interact with the light quark at large distances, and these soft contributions are not described by the local OPE~\cite{Ioffe:1982ia, Nesterenko:1982gc}. Therefore, we use the sum rules only for $Q^2 \geq 1~\mathrm{GeV}^2$, where these contributions are suppressed, and the region $Q^2 < 1~\mathrm{GeV}^2$ is described by the fit discussed below.

\begin{figure*}[htb!]
\centering
\includegraphics[width=\textwidth]{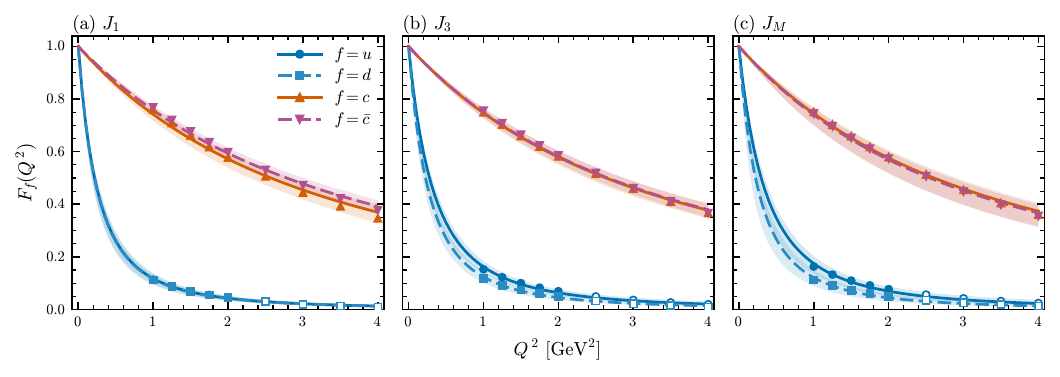}
\caption{The form factors of the $u$, $d$, $c$ and $\bar c$ lines of the $\Pc$ state for the currents $J_1$ (a), $J_3$ (b) and $J_M$ (c) as functions of $Q^2$. The points are the results of the sum rule at the center of the working region. The filled points lie in the fit region of the line, $1~\mathrm{GeV}^2 \leq Q^2 \leq 2~\mathrm{GeV}^2$ for the light lines and $1~\mathrm{GeV}^2 \leq Q^2 \leq 4~\mathrm{GeV}^2$ for the heavy lines, and the open points are not used in the fit. The curves are the dipole fits, and the bands show their uncertainties.}
\label{fig:ffPc}
\end{figure*}

\begin{figure*}[htb!]
\centering
\includegraphics[width=\textwidth]{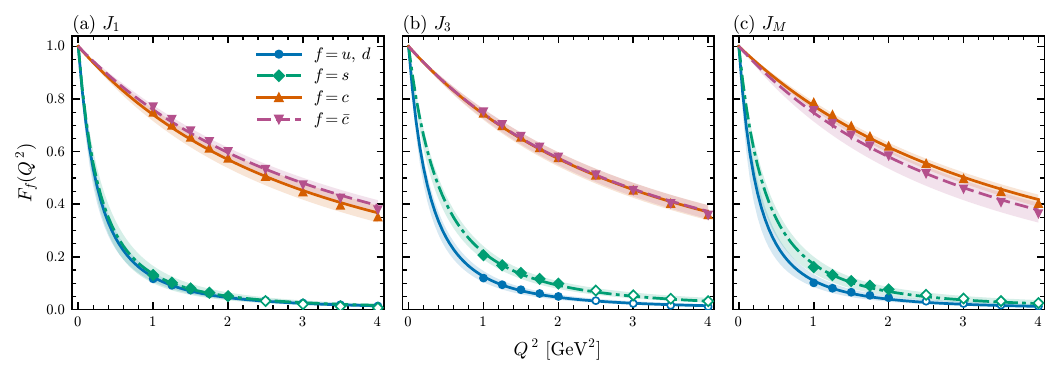}
\caption{The form factors of the $u$ ($=d$), $s$, $c$ and $\bar c$ lines of the $\Pcs$ state for the currents $J_1$ (a), $J_3$ (b) and $J_M$ (c) as functions of $Q^2$. The notation is the same as in Fig.~\ref{fig:ffPc}.}
\label{fig:ffPcs}
\end{figure*}

We extract the radii with a dipole fit, in which the form factor of each line is fitted to
\begin{align}
F_f(Q^2) = \Big(1+\frac{\langle r_f^2\rangle\, Q^2}{12}\Big)^{-2},
\label{dipole}
\end{align}
and only $\langle r_f^2\rangle$ is fitted. The normalization is fixed by charge conservation, since the charge of each line is known exactly. The fit region is $1~\mathrm{GeV}^2 \leq Q^2 \leq 4~\mathrm{GeV}^2$ for the heavy lines. The form factors of the light lines decrease much faster, and they fall below $10\%$ of their normalization at $Q^2 \simeq 2~\mathrm{GeV}^2$. Therefore, the fit region of the light lines is restricted to $1~\mathrm{GeV}^2 \leq Q^2 \leq 2~\mathrm{GeV}^2$. When this region is extended to $4~\mathrm{GeV}^2$, the radii of the light lines change by less than $0.01~\mathrm{fm}^2$. In the fit regions, the dipole form describes the results of the sum rule within about $7\%$ for the heavy lines and within about $13\%$ for the light lines.

We estimate the uncertainties of the radii from three sources. The parametric uncertainty is obtained by varying $M^2$ between the ends of the working region, $\sqrt{s_0}$ by $\pm 0.1$~GeV and the input parameters within their errors, with the working region kept fixed. The fit-range uncertainty is the largest deviation obtained by repeating the fit in the regions $[1.25, 2]$, $[1.5, 2]$, $[1, 1.75]$ and $[1, 1.5]~\mathrm{GeV}^2$ for the light lines and $[1.5, 4]$, $[2, 4]$, $[1, 3]$ and $[1, 2.5]~\mathrm{GeV}^2$ for the heavy lines. The shape uncertainty is obtained by replacing the dipole with the multipole form $\big[1+\langle r_f^2\rangle Q^2/(6n_f)\big]^{-n_f}$, in which the power $n_f$ is also fitted. The three uncertainties are added in quadrature, separately for the upper and the lower ones, and the bands in Figs.~\ref{fig:ffPc} and \ref{fig:ffPcs} are obtained with the same procedure at each value of $Q^2$. For the radii of the states, each variation is applied to all lines simultaneously, and the radius of the state is recalculated from Eq.~(\ref{stateradii}). The contributions of the individual sources to the radii of the quark lines and of the states are given in Appendix~\ref{app:budget}. For the light lines, the shape uncertainty gives the largest part of the upper uncertainty, with the exception of the $s$ line of the current $J_1$, for which $m_0^2$ gives the largest contribution. Apart from this line, the largest parametric contribution comes from the continuum threshold for the currents $J_1$ and $J_3$ and from the Borel parameter for the current $J_M$, whose working region is wider. For the heavy lines, the total uncertainties are below $0.02~\mathrm{fm}^2$, and they come mainly from $m_0^2$, the Borel parameter and the shape.

\subsection{Charge radii}\label{subsec:radii}

The obtained radii are given in Table~\ref{tab:radii}. For the six currents, the radii of the charm quark and antiquark lines are $\langle r_c^2\rangle \simeq \langle r_{\bar c}^2\rangle \simeq 0.064$--$0.076~\mathrm{fm}^2$, which correspond to $\sqrt{\langle r_c^2\rangle} \simeq 0.25$--$0.28$~fm, and the difference $\langle r_c^2\rangle - \langle r_{\bar c}^2\rangle$ is below $0.01~\mathrm{fm}^2$ in magnitude. The radii of the light-quark lines are $\langle r^2\rangle \simeq 0.54$--$0.94~\mathrm{fm}^2$, which correspond to about $0.7$--$1.0$~fm. Therefore, the distributions of the charm quark and antiquark are compact, and the size of the charge distribution is determined by the light quarks.

\begin{table*}[htb!]
\centering
\addtolength{\tabcolsep}{2pt}
\caption{The radii $\langle r_f^2\rangle$ of the quark lines, the difference of the heavy-line radii and the charge radii $\langle r^2\rangle$ of the states for the six currents, in units of fm$^2$. For the $\Pcs$ state, $\langle r_u^2\rangle = \langle r_d^2\rangle$ in the isospin limit. The uncertainties contain the parametric, fit-range and shape uncertainties added in quadrature.}
\label{tab:radii}
\renewcommand{\arraystretch}{1.4}
\begin{tabular}{llccccccc}
\hline\hline
State & Current & $\langle r_u^2\rangle$ & $\langle r_d^2\rangle$ & $\langle r_s^2\rangle$ & $\langle r_c^2\rangle$ & $\langle r_{\bar c}^2\rangle$ & $\langle r_c^2\rangle - \langle r_{\bar c}^2\rangle$ & $\langle r^2\rangle$ \\
\hline\hline
\multirow{3}{*}{$\Pc$} & $J_1$ & $0.89^{+0.22}_{-0.11}$ & $0.90^{+0.20}_{-0.09}$ & --- & $0.075^{+0.009}_{-0.012}$ & $0.070^{+0.006}_{-0.008}$ & $0.006^{+0.003}_{-0.004}$ & $0.89^{+0.24}_{-0.13}$ \\
 & $J_3$ & $0.69^{+0.24}_{-0.08}$ & $0.86^{+0.24}_{-0.10}$ & --- & $0.073^{+0.008}_{-0.007}$ & $0.073^{+0.007}_{-0.008}$ & $0.001^{+0.002}_{-0.001}$ & $0.64^{+0.24}_{-0.07}$ \\
 & $J_M$ & $0.65^{+0.30}_{-0.09}$ & $0.87^{+0.46}_{-0.14}$ & --- & $0.074^{+0.016}_{-0.009}$ & $0.076^{+0.015}_{-0.009}$ & $-0.002^{+0.002}_{-0.001}$ & $0.57^{+0.25}_{-0.07}$ \\
\hline
\multirow{3}{*}{$\Pcs$} & $J_1$ & $0.86^{+0.29}_{-0.09}$ & $0.86^{+0.29}_{-0.09}$ & $0.80^{+0.20}_{-0.13}$ & $0.076^{+0.009}_{-0.009}$ & $0.069^{+0.005}_{-0.008}$ & $0.007^{+0.004}_{-0.003}$ & $0.02^{+0.08}_{-0.06}$ \\
 & $J_3$ & $0.85^{+0.25}_{-0.10}$ & $0.85^{+0.25}_{-0.10}$ & $0.54^{+0.15}_{-0.05}$ & $0.075^{+0.008}_{-0.008}$ & $0.074^{+0.007}_{-0.008}$ & $0.001^{+0.002}_{-0.001}$ & $0.10^{+0.04}_{-0.02}$ \\
 & $J_M$ & $0.94^{+0.51}_{-0.14}$ & $0.94^{+0.51}_{-0.14}$ & $0.66^{+0.30}_{-0.09}$ & $0.064^{+0.005}_{-0.007}$ & $0.073^{+0.012}_{-0.009}$ & $-0.009^{+0.003}_{-0.008}$ & $0.09^{+0.07}_{-0.02}$ \\
\hline\hline
\end{tabular}
\end{table*}

\begin{figure}[htb!]
\centering
\includegraphics[width=\columnwidth]{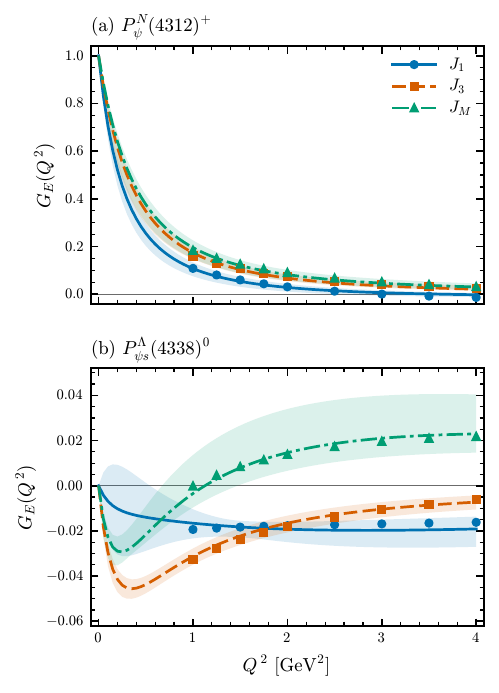}
\caption{The charge form factors of the $\Pc$ (a) and $\Pcs$ (b) states for the currents $J_1$, $J_3$ and $J_M$ as functions of $Q^2$. The curves are obtained from the dipole fits of the line form factors with Eq.~(\ref{states}), the bands show their uncertainties, and the points are the results of the sum rule at the center of the working region.}
\label{fig:state}
\end{figure}

For the $\Pc$ state, we obtain $\langle r^2\rangle = 0.89^{+0.24}_{-0.13}$, $0.64^{+0.24}_{-0.07}$ and $0.57^{+0.25}_{-0.07}~\mathrm{fm}^2$ for the currents $J_1$, $J_3$ and $J_M$, respectively, which correspond to $\sqrt{\langle r^2\rangle} = 0.95^{+0.12}_{-0.07}$, $0.80^{+0.14}_{-0.04}$ and $0.76^{+0.15}_{-0.05}$~fm. In Fig.~\ref{fig:state}(a), we show the charge form factor of this state for the three currents. Since the heavy-line difference is small, the radius follows from Eq.~(\ref{stateradii}) mainly through the light lines. It is determined mainly by $\langle r_u^2\rangle$, which enters with the weight $4/3$, and it is reduced by the $d$ line when $\langle r_d^2\rangle$ is larger than $\langle r_u^2\rangle$. The obtained values are of the same order as the charge radius of the proton, $\langle r^2\rangle_p \simeq 0.71~\mathrm{fm}^2$~\cite{ParticleDataGroup:2024cfk}, whose light quarks carry the same charges as those of the $\Pc$ state. The values obtained with the three currents are consistent with each other within the uncertainties. The largest one is obtained with the current $J_1$, in which the two $u$ quarks sit in two scalar diquarks, and the smaller values of the currents $J_3$ and $J_M$ come from the smaller radius of the $u$ line.

For the $\Pcs$ state, we obtain $\langle r^2\rangle = 0.02^{+0.08}_{-0.06}$, $0.10^{+0.04}_{-0.02}$ and $0.09^{+0.07}_{-0.02}~\mathrm{fm}^2$ for the currents $J_1$, $J_3$ and $J_M$, respectively. The charge form factor of this state is shown in Fig.~\ref{fig:state}(b). According to Eq.~(\ref{stateradii}), the radius of this neutral state is given by one third of the difference of the radii of the $q=u,d$ lines and of the $s$ line, together with the small contribution of the heavy lines. For the currents $J_3$ and $J_M$, the $s$ line is more compact than the $u$ and $d$ lines, and the positive charge of the $u$ quark is distributed at larger distances than the negative charge of the $s$ quark, which gives a positive radius. For the current $J_1$, in which the $s$ quark forms a scalar diquark with the charm quark and the $u$ and $d$ quarks form a scalar diquark, the three light lines have close radii, and the obtained value is consistent with zero. As a result, the charge radius of the $\Pcs$ state is small for the three currents. For the currents $J_3$ and $J_M$, it is positive within the uncertainties, while the radius of the neutron, $\langle r^2\rangle_n \simeq -0.116~\mathrm{fm}^2$~\cite{ParticleDataGroup:2024cfk}, is negative. Since the radius of this state is a small difference of the line radii, it is more sensitive to the uncertainties of the individual lines than the radius of the $\Pc$ state, and its relative uncertainty is larger.

\begin{figure}[htb!]
\centering
\includegraphics[width=\columnwidth]{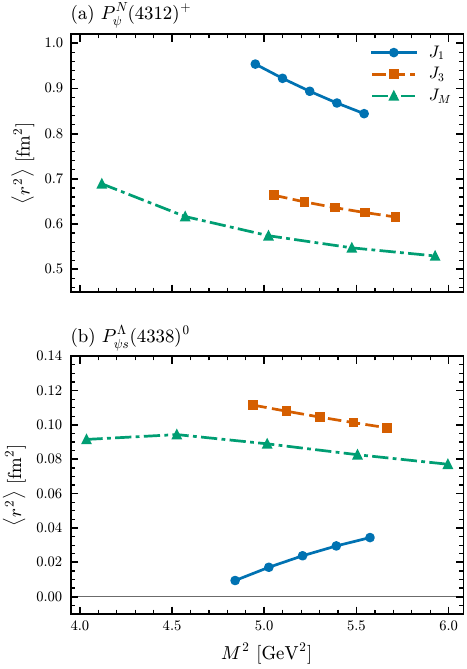}
\caption{The charge radii of the $\Pc$ (a) and $\Pcs$ (b) states for the currents $J_1$, $J_3$ and $J_M$ as functions of $M^2$ in the working regions of the three-point sum rules, with $\sqrt{s_0}=4.9$~GeV and the central values of the input parameters. The points correspond to the ends, the quarter points and the center of the working regions.}
\label{fig:radiiM2}
\end{figure}

In Fig.~\ref{fig:radiiM2}, we show the dependence of the charge radii of the two states on $M^2$ in the working regions of the three-point sum rules, with $\sqrt{s_0}=4.9$~GeV and the central values of the input parameters. For the $\Pc$ state, the radius decreases with increasing $M^2$ for the three currents, and the largest change, $0.16~\mathrm{fm}^2$, is obtained with the current $J_M$, whose working region is the widest. For the $\Pcs$ state, the radii change by less than $0.03~\mathrm{fm}^2$ in the working regions. For the current $J_1$, this change is comparable with the central value, since the radius of this state is obtained from the differences of the line radii. In all cases, the deviations from the values at the center of the working region are smaller than the total uncertainties given in Table~\ref{tab:radii}, which contain the variation of $M^2$ between the ends of the working region.

At this point it should be noted that the $\Pcn$ state has been studied as a $\Sigma_c\bar D$ molecule in the coupled-channel approach of Ref.~\cite{Ponkhuha:2026pmk}. For pointlike constituents, the charge radius $\langle r^2\rangle_E = 0.082 - 0.045i~\mathrm{fm}^2$ has been obtained there for one of the two parameter sets, and in this value the contributions of the meson and the baryon largely cancel. When the finite size of the constituents is included with the vector-meson dominance at the quark level, the value $\langle r^2\rangle_E = 0.47 - 0.04i~\mathrm{fm}^2$ has been found for the same parameter set. The real part of the latter value is of the same order as our result $\langle r^2\rangle = 0.57^{+0.25}_{-0.07}~\mathrm{fm}^2$ for the meson--baryon current. In the same approach, the charm radius, which is equal to our $\langle r_c^2\rangle - \langle r_{\bar c}^2\rangle$, has been obtained as $-0.115 + 0.063i~\mathrm{fm}^2$, since the anticharm quark resides in the lighter constituent of the molecule. In the present approach, the charm quark and antiquark have nearly the same distributions for all currents, and $\langle r_c^2\rangle - \langle r_{\bar c}^2\rangle$ is smaller by more than an order of magnitude. Therefore, the separation of the two constituents of a molecule, which is described by the meson--baryon dynamics in Ref.~\cite{Ponkhuha:2026pmk}, does not appear in the local OPE used here. For the $\Pcs$ state, to our knowledge, the charge radius has not been calculated in other approaches.

\subsection{Dependence on the interpolating current}\label{subsec:currentdep}

The radii obtained with the three currents are consistent with each other within the uncertainties. The radii of the heavy lines lie between $0.064$ and $0.076~\mathrm{fm}^2$ for all currents, and the dependence on the current comes mainly from the light lines. For the $\Pc$ state, the radius of the $u$ line lies between $0.65$ and $0.89~\mathrm{fm}^2$, while the radius of the $d$ line lies between $0.86$ and $0.90~\mathrm{fm}^2$. For the $\Pcs$ state, the radius of the $s$ line lies between $0.54$ and $0.80~\mathrm{fm}^2$, while the radii of the $u$ and $d$ lines lie between $0.85$ and $0.94~\mathrm{fm}^2$. Therefore, the dependence on the current comes from the $u$ line for the $\Pc$ state and from the $s$ line for the $\Pcs$ state, and these lines also determine the differences between the charge radii obtained with the three currents.

The meson--baryon current $J_M$ gives the smallest charge radius for the $\Pc$ state, while for the $\Pcs$ state the currents $J_3$ and $J_M$ give close values. In both states, the difference between the currents $J_3$ and $J_M$ is smaller than the difference between the two diquark--diquark--antiquark currents $J_1$ and $J_3$, and the obtained radii do not distinguish the meson--baryon current from the diquark--diquark--antiquark currents. A local interpolating current creates all five quarks at the same space-time point, and the distinction between the meson--baryon and the diquark--diquark--antiquark currents is a distinction in the color and spin structure of the operator. The size of the state is determined by the dynamics in the correlation function, which in the present OPE consists of the free quark propagation and the vacuum condensates. Therefore, the dependence of the radii on the current does not distinguish between compact and molecular configurations of the states.

\section{Concluding remarks}\label{sum}

The $\Pc$ and $\Pcs$ states contain a charm quark--antiquark pair and three light quarks, and their internal structure is not yet understood. In this study, we have calculated the charge form factors and the charge radii of these states with the help of three-point QCD sum rules, using diquark--diquark--antiquark currents and a meson--baryon current for each state. The OPE has been computed up to dimension thirteen, the contributions of the positive-parity states have been removed with a parity projection, and the mass and the current coupling of the state have been eliminated by taking the ratio of the three-point and two-point sum rules. The charge form factor has been decomposed into the contributions of the quark lines with unit charges, the working regions have been determined with the same criteria for all currents, and the radii have been extracted from dipole fits in which the charge of each line has been fixed at $Q^2=0$. Results have been given for the currents $J_1$, $J_3$ and $J_M$, for which both the mass and the form-factor sum rules satisfy the criteria.

For all currents, we have obtained $\langle r^2\rangle \simeq 0.06$--$0.08~\mathrm{fm}^2$ for the charm quark and antiquark lines and $\langle r^2\rangle \simeq 0.54$--$0.94~\mathrm{fm}^2$ for the light-quark lines, and the size of the charge distribution is set by the light quarks. For the $\Pc$ state, we have obtained $\langle r^2\rangle = 0.89^{+0.24}_{-0.13}$, $0.64^{+0.24}_{-0.07}$ and $0.57^{+0.25}_{-0.07}~\mathrm{fm}^2$ for the currents $J_1$, $J_3$ and $J_M$, respectively, which are of the same order as the charge radius of the proton. For the neutral $\Pcs$ state, the contributions of the light quarks largely cancel, and we have obtained the small values $\langle r^2\rangle = 0.02^{+0.08}_{-0.06}$, $0.10^{+0.04}_{-0.02}$ and $0.09^{+0.07}_{-0.02}~\mathrm{fm}^2$, respectively. For the currents $J_3$ and $J_M$, the positive sign follows from the more compact distribution of the $s$ quark. The charm quark and antiquark have nearly the same distributions in both states, and the dependence of the results on the current comes mainly from the light lines. Since the difference between the currents $J_3$ and $J_M$ is smaller than the difference between the two diquark--diquark--antiquark currents, the present results do not distinguish between compact and molecular configurations of the states. Our results can be compared with future lattice QCD calculations and with other theoretical approaches.

\appendix
\onecolumngrid
\raggedbottom

\section{Uncertainty budget}\label{app:budget}

In Tables~\ref{tab:budgetPc} and \ref{tab:budgetPcs}, we give the contributions of the individual sources to the uncertainties of the radii of the quark lines and of the charge radii of the $\Pc$ and $\Pcs$ states, respectively. The sources and their combination are described in Sec.~\ref{subsec:ff}.

\begin{table}[H]
\centering
\caption{Contributions of the individual sources to the uncertainties of the radii of the quark lines and of the charge radius $\langle r^2\rangle$ of the $\Pc$ state, in units of fm$^2$. The third column gives the central values.}
\label{tab:budgetPc}
\renewcommand{\arraystretch}{1.4}
\setlength{\tabcolsep}{5pt}
\begin{tabular}{llcccccccccc}
\hline\hline
Current & Radius & Value & $M^2$ & $\sqrt{s_0}$ & $m_c$ & $\langle\bar qq\rangle$ & $\langle g_s^2G^2\rangle$ & $m_0^2$ & Fit range & Shape & Total \\
\hline\hline
\multirow{5}{*}{$J_1$} & $\langle r_u^2\rangle$ & $0.89$ & $^{+0.048}_{-0.041}$ & $^{+0.101}_{-0.073}$ & $^{+0.009}_{-0.009}$ & $^{+0.047}_{-0.043}$ & $^{+0.012}_{-0.011}$ & $^{+0.084}_{-0.054}$ & $^{+0.006}_{-0.025}$ & $^{+0.161}_{-0.000}$ & $^{+0.219}_{-0.112}$ \\
 & $\langle r_d^2\rangle$ & $0.90$ & $^{+0.015}_{-0.017}$ & $^{+0.090}_{-0.072}$ & $^{+0.009}_{-0.009}$ & $^{+0.048}_{-0.043}$ & $^{+0.007}_{-0.007}$ & $^{+0.020}_{-0.025}$ & $^{+0.007}_{-0.026}$ & $^{+0.168}_{-0.000}$ & $^{+0.198}_{-0.093}$ \\
 & $\langle r_c^2\rangle$ & $0.075$ & $^{+0.002}_{-0.002}$ & $^{+0.002}_{-0.002}$ & {\scriptsize $<0.001$} & $^{+0.001}_{-0.001}$ & $^{+0.001}_{-0.001}$ & $^{+0.008}_{-0.006}$ & $^{+0.002}_{-0.003}$ & $^{+0.000}_{-0.010}$ & $^{+0.009}_{-0.012}$ \\
 & $\langle r_{\bar c}^2\rangle$ & $0.070$ & $^{+0.001}_{-0.001}$ & $^{+0.002}_{-0.001}$ & {\scriptsize $<0.001$} & $^{+0.001}_{-0.001}$ & $^{+0.001}_{-0.001}$ & $^{+0.006}_{-0.005}$ & $^{+0.001}_{-0.002}$ & $^{+0.000}_{-0.006}$ & $^{+0.006}_{-0.008}$ \\
 & $\langle r^2\rangle$ & $0.89$ & $^{+0.060}_{-0.050}$ & $^{+0.105}_{-0.073}$ & $^{+0.010}_{-0.009}$ & $^{+0.046}_{-0.042}$ & $^{+0.013}_{-0.012}$ & $^{+0.122}_{-0.079}$ & $^{+0.005}_{-0.024}$ & $^{+0.156}_{-0.000}$ & $^{+0.237}_{-0.129}$ \\
\hline
\multirow{5}{*}{$J_3$} & $\langle r_u^2\rangle$ & $0.69$ & $^{+0.032}_{-0.025}$ & $^{+0.066}_{-0.054}$ & $^{+0.007}_{-0.007}$ & $^{+0.031}_{-0.028}$ & $^{+0.006}_{-0.006}$ & $^{+0.028}_{-0.020}$ & $^{+0.011}_{-0.030}$ & $^{+0.225}_{-0.000}$ & $^{+0.241}_{-0.076}$ \\
 & $\langle r_d^2\rangle$ & $0.86$ & $^{+0.045}_{-0.038}$ & $^{+0.087}_{-0.066}$ & $^{+0.008}_{-0.008}$ & $^{+0.024}_{-0.022}$ & $^{+0.007}_{-0.007}$ & $^{+0.075}_{-0.061}$ & $^{+0.008}_{-0.030}$ & $^{+0.206}_{-0.000}$ & $^{+0.242}_{-0.105}$ \\
 & $\langle r_c^2\rangle$ & $0.073$ & $^{+0.003}_{-0.002}$ & $^{+0.001}_{-0.001}$ & {\scriptsize $<0.001$} & $^{+0.002}_{-0.002}$ & {\scriptsize $<0.001$} & $^{+0.007}_{-0.005}$ & $^{+0.001}_{-0.001}$ & $^{+0.000}_{-0.003}$ & $^{+0.008}_{-0.007}$ \\
 & $\langle r_{\bar c}^2\rangle$ & $0.073$ & $^{+0.003}_{-0.002}$ & $^{+0.001}_{-0.001}$ & {\scriptsize $<0.001$} & $^{+0.001}_{-0.001}$ & {\scriptsize $<0.001$} & $^{+0.006}_{-0.005}$ & $^{+0.001}_{-0.001}$ & $^{+0.000}_{-0.005}$ & $^{+0.007}_{-0.008}$ \\
 & $\langle r^2\rangle$ & $0.64$ & $^{+0.027}_{-0.021}$ & $^{+0.059}_{-0.050}$ & $^{+0.006}_{-0.006}$ & $^{+0.033}_{-0.029}$ & $^{+0.006}_{-0.005}$ & $^{+0.013}_{-0.007}$ & $^{+0.012}_{-0.031}$ & $^{+0.233}_{-0.000}$ & $^{+0.245}_{-0.070}$ \\
\hline
\multirow{5}{*}{$J_M$} & $\langle r_u^2\rangle$ & $0.65$ & $^{+0.126}_{-0.059}$ & $^{+0.052}_{-0.043}$ & $^{+0.006}_{-0.006}$ & $^{+0.028}_{-0.025}$ & $^{+0.005}_{-0.005}$ & $^{+0.015}_{-0.010}$ & $^{+0.013}_{-0.033}$ & $^{+0.262}_{-0.000}$ & $^{+0.298}_{-0.085}$ \\
 & $\langle r_d^2\rangle$ & $0.87$ & $^{+0.162}_{-0.104}$ & $^{+0.067}_{-0.052}$ & $^{+0.007}_{-0.007}$ & $^{+0.018}_{-0.016}$ & $^{+0.008}_{-0.008}$ & $^{+0.083}_{-0.065}$ & $^{+0.016}_{-0.050}$ & $^{+0.416}_{-0.000}$ & $^{+0.459}_{-0.144}$ \\
 & $\langle r_c^2\rangle$ & $0.074$ & $^{+0.015}_{-0.006}$ & $^{+0.001}_{-0.001}$ & {\scriptsize $<0.001$} & $^{+0.001}_{-0.001}$ & {\scriptsize $<0.001$} & $^{+0.006}_{-0.005}$ & $^{+0.001}_{-0.001}$ & $^{+0.000}_{-0.005}$ & $^{+0.016}_{-0.009}$ \\
 & $\langle r_{\bar c}^2\rangle$ & $0.076$ & $^{+0.014}_{-0.005}$ & $^{+0.001}_{-0.001}$ & {\scriptsize $<0.001$} & $^{+0.001}_{-0.001}$ & $^{+0.001}_{-0.001}$ & $^{+0.007}_{-0.005}$ & $^{+0.001}_{-0.001}$ & $^{+0.000}_{-0.004}$ & $^{+0.015}_{-0.009}$ \\
 & $\langle r^2\rangle$ & $0.57$ & $^{+0.115}_{-0.045}$ & $^{+0.048}_{-0.040}$ & $^{+0.005}_{-0.005}$ & $^{+0.032}_{-0.029}$ & $^{+0.004}_{-0.004}$ & $^{+0.009}_{-0.009}$ & $^{+0.011}_{-0.027}$ & $^{+0.211}_{-0.000}$ & $^{+0.247}_{-0.073}$ \\
\hline\hline
\end{tabular}
\end{table}

\begin{table}[H]
\centering
\caption{The same as Table~\ref{tab:budgetPc} for the $\Pcs$ state, where $\langle r_q^2\rangle$ is the radius of the $u$ and $d$ lines and $\kappa = \langle\bar ss\rangle/\langle\bar qq\rangle$.}
\label{tab:budgetPcs}
\renewcommand{\arraystretch}{1.4}
\setlength{\tabcolsep}{5pt}
\begin{tabular}{llcccccccccccc}
\hline\hline
Current & Radius & Value & $M^2$ & $\sqrt{s_0}$ & $m_c$ & $\langle\bar qq\rangle$ & $\langle g_s^2G^2\rangle$ & $m_0^2$ & $m_s$ & $\kappa$ & Fit range & Shape & Total \\
\hline\hline
\multirow{5}{*}{$J_1$} & $\langle r_q^2\rangle$ & $0.86$ & $^{+0.020}_{-0.020}$ & $^{+0.071}_{-0.059}$ & $^{+0.007}_{-0.007}$ & $^{+0.046}_{-0.041}$ & $^{+0.006}_{-0.005}$ & $^{+0.036}_{-0.038}$ & {\scriptsize $<0.001$} & $^{+0.005}_{-0.004}$ & $^{+0.011}_{-0.037}$ & $^{+0.272}_{-0.000}$ & $^{+0.288}_{-0.092}$ \\
 & $\langle r_s^2\rangle$ & $0.80$ & $^{+0.068}_{-0.055}$ & $^{+0.089}_{-0.061}$ & $^{+0.008}_{-0.008}$ & $^{+0.026}_{-0.025}$ & $^{+0.011}_{-0.011}$ & $^{+0.142}_{-0.093}$ & $^{+0.001}_{-0.001}$ & $^{+0.030}_{-0.031}$ & $^{+0.002}_{-0.013}$ & $^{+0.075}_{-0.000}$ & $^{+0.200}_{-0.131}$ \\
 & $\langle r_c^2\rangle$ & $0.076$ & $^{+0.004}_{-0.003}$ & $^{+0.002}_{-0.002}$ & {\scriptsize $<0.001$} & $^{+0.001}_{-0.001}$ & $^{+0.001}_{-0.001}$ & $^{+0.008}_{-0.006}$ & {\scriptsize $<0.001$} & {\scriptsize $<0.001$} & $^{+0.001}_{-0.002}$ & $^{+0.000}_{-0.006}$ & $^{+0.009}_{-0.009}$ \\
 & $\langle r_{\bar c}^2\rangle$ & $0.069$ & $^{+0.001}_{-0.001}$ & $^{+0.001}_{-0.001}$ & {\scriptsize $<0.001$} & $^{+0.001}_{-0.001}$ & $^{+0.001}_{-0.001}$ & $^{+0.005}_{-0.004}$ & {\scriptsize $<0.001$} & {\scriptsize $<0.001$} & $^{+0.001}_{-0.002}$ & $^{+0.000}_{-0.006}$ & $^{+0.005}_{-0.008}$ \\
 & $\langle r^2\rangle$ & $0.02$ & $^{+0.011}_{-0.014}$ & $^{+0.001}_{-0.006}$ & {\scriptsize $<0.001$} & $^{+0.007}_{-0.005}$ & $^{+0.002}_{-0.002}$ & $^{+0.041}_{-0.058}$ & {\scriptsize $<0.001$} & $^{+0.012}_{-0.011}$ & $^{+0.003}_{-0.008}$ & $^{+0.066}_{-0.000}$ & $^{+0.080}_{-0.062}$ \\
\hline
\multirow{5}{*}{$J_3$} & $\langle r_q^2\rangle$ & $0.85$ & $^{+0.047}_{-0.038}$ & $^{+0.088}_{-0.068}$ & $^{+0.009}_{-0.008}$ & $^{+0.030}_{-0.028}$ & $^{+0.007}_{-0.007}$ & $^{+0.055}_{-0.045}$ & $^{+0.001}_{-0.001}$ & $^{+0.014}_{-0.015}$ & $^{+0.009}_{-0.031}$ & $^{+0.218}_{-0.000}$ & $^{+0.249}_{-0.101}$ \\
 & $\langle r_s^2\rangle$ & $0.54$ & $^{+0.026}_{-0.019}$ & $^{+0.042}_{-0.036}$ & $^{+0.005}_{-0.004}$ & $^{+0.018}_{-0.016}$ & $^{+0.004}_{-0.004}$ & $^{+0.021}_{-0.015}$ & $^{+0.001}_{-0.001}$ & $^{+0.017}_{-0.018}$ & $^{+0.008}_{-0.019}$ & $^{+0.135}_{-0.000}$ & $^{+0.148}_{-0.053}$ \\
 & $\langle r_c^2\rangle$ & $0.075$ & $^{+0.004}_{-0.002}$ & $^{+0.001}_{-0.001}$ & {\scriptsize $<0.001$} & $^{+0.001}_{-0.001}$ & {\scriptsize $<0.001$} & $^{+0.007}_{-0.006}$ & {\scriptsize $<0.001$} & $^{+0.001}_{-0.001}$ & $^{+0.001}_{-0.001}$ & $^{+0.000}_{-0.004}$ & $^{+0.008}_{-0.008}$ \\
 & $\langle r_{\bar c}^2\rangle$ & $0.074$ & $^{+0.004}_{-0.003}$ & $^{+0.001}_{-0.001}$ & {\scriptsize $<0.001$} & $^{+0.001}_{-0.001}$ & {\scriptsize $<0.001$} & $^{+0.006}_{-0.005}$ & {\scriptsize $<0.001$} & $^{+0.001}_{-0.000}$ & $^{+0.001}_{-0.002}$ & $^{+0.000}_{-0.005}$ & $^{+0.007}_{-0.008}$ \\
 & $\langle r^2\rangle$ & $0.10$ & $^{+0.007}_{-0.006}$ & $^{+0.015}_{-0.011}$ & $^{+0.001}_{-0.001}$ & $^{+0.004}_{-0.004}$ & $^{+0.001}_{-0.001}$ & $^{+0.012}_{-0.011}$ & {\scriptsize $<0.001$} & $^{+0.001}_{-0.001}$ & $^{+0.001}_{-0.004}$ & $^{+0.029}_{-0.000}$ & $^{+0.036}_{-0.018}$ \\
\hline
\multirow{5}{*}{$J_M$} & $\langle r_q^2\rangle$ & $0.94$ & $^{+0.137}_{-0.108}$ & $^{+0.070}_{-0.055}$ & $^{+0.007}_{-0.007}$ & $^{+0.037}_{-0.035}$ & $^{+0.009}_{-0.008}$ & $^{+0.025}_{-0.025}$ & $^{+0.001}_{-0.001}$ & $^{+0.013}_{-0.014}$ & $^{+0.017}_{-0.056}$ & $^{+0.482}_{-0.000}$ & $^{+0.509}_{-0.141}$ \\
 & $\langle r_s^2\rangle$ & $0.66$ & $^{+0.115}_{-0.067}$ & $^{+0.037}_{-0.031}$ & $^{+0.004}_{-0.004}$ & $^{+0.020}_{-0.018}$ & $^{+0.002}_{-0.002}$ & $^{+0.006}_{-0.005}$ & {\scriptsize $<0.001$} & $^{+0.019}_{-0.019}$ & $^{+0.013}_{-0.034}$ & $^{+0.268}_{-0.000}$ & $^{+0.295}_{-0.085}$ \\
 & $\langle r_c^2\rangle$ & $0.064$ & $^{+0.004}_{-0.002}$ & $^{+0.001}_{-0.001}$ & {\scriptsize $<0.001$} & $^{+0.001}_{-0.001}$ & $^{+0.001}_{-0.001}$ & $^{+0.003}_{-0.002}$ & {\scriptsize $<0.001$} & {\scriptsize $<0.001$} & $^{+0.001}_{-0.002}$ & $^{+0.000}_{-0.006}$ & $^{+0.005}_{-0.007}$ \\
 & $\langle r_{\bar c}^2\rangle$ & $0.073$ & $^{+0.011}_{-0.005}$ & $^{+0.001}_{-0.001}$ & {\scriptsize $<0.001$} & $^{+0.001}_{-0.001}$ & $^{+0.001}_{-0.001}$ & $^{+0.005}_{-0.004}$ & {\scriptsize $<0.001$} & {\scriptsize $<0.001$} & $^{+0.001}_{-0.002}$ & $^{+0.000}_{-0.006}$ & $^{+0.012}_{-0.009}$ \\
 & $\langle r^2\rangle$ & $0.09$ & $^{+0.003}_{-0.012}$ & $^{+0.011}_{-0.008}$ & $^{+0.001}_{-0.001}$ & $^{+0.006}_{-0.006}$ & $^{+0.002}_{-0.002}$ & $^{+0.009}_{-0.009}$ & {\scriptsize $<0.001$} & $^{+0.002}_{-0.002}$ & $^{+0.001}_{-0.008}$ & $^{+0.071}_{-0.000}$ & $^{+0.073}_{-0.020}$ \\
\hline\hline
\end{tabular}
\end{table}

\section{Line form factors}\label{app:ff}

In Tables~\ref{tab:ffPc} and \ref{tab:ffPcs}, we give the form factors of the quark lines obtained from the sum rules at the center of the working region with the central values of the input parameters. These values are shown as points in Figs.~\ref{fig:ffPc} and \ref{fig:ffPcs}, and the dipole fits of Sec.~\ref{subsec:ff} are carried out with them.

\begin{table}[H]
\centering
\caption{The form factors $F_f(Q^2)$ of the quark lines of the $\Pc$ state obtained from the sum rules at the center of the working region and with the central values of the input parameters.}
\label{tab:ffPc}
\renewcommand{\arraystretch}{1.25}
\setlength{\tabcolsep}{4pt}
\small
\begin{tabular}{ccccccccccccc}
\hline\hline
 & \multicolumn{4}{c}{$J_1$} & \multicolumn{4}{c}{$J_3$} & \multicolumn{4}{c}{$J_M$} \\
\cmidrule(lr){2-5} \cmidrule(lr){6-9} \cmidrule(lr){10-13}
$Q^2$ (GeV$^2$) & $F_u$ & $F_d$ & $F_c$ & $F_{\bar c}$ & $F_u$ & $F_d$ & $F_c$ & $F_{\bar c}$ & $F_u$ & $F_d$ & $F_c$ & $F_{\bar c}$ \\
\hline
$1.00$ & $0.1133$ & $0.1121$ & $0.7604$ & $0.7679$ & $0.1531$ & $0.1180$ & $0.7496$ & $0.7556$ & $0.1635$ & $0.1127$ & $0.7505$ & $0.7446$ \\
$1.25$ & $0.0882$ & $0.0871$ & $0.7089$ & $0.7203$ & $0.1231$ & $0.0928$ & $0.7028$ & $0.7080$ & $0.1330$ & $0.0904$ & $0.7026$ & $0.6964$ \\
$1.50$ & $0.0697$ & $0.0688$ & $0.6616$ & $0.6764$ & $0.1007$ & $0.0741$ & $0.6597$ & $0.6641$ & $0.1101$ & $0.0737$ & $0.6585$ & $0.6520$ \\
$1.75$ & $0.0557$ & $0.0550$ & $0.6180$ & $0.6357$ & $0.0834$ & $0.0597$ & $0.6198$ & $0.6234$ & $0.0922$ & $0.0608$ & $0.6177$ & $0.6111$ \\
$2.00$ & $0.0448$ & $0.0445$ & $0.5777$ & $0.5980$ & $0.0698$ & $0.0485$ & $0.5829$ & $0.5858$ & $0.0779$ & $0.0505$ & $0.5800$ & $0.5734$ \\
$2.50$ & $0.0294$ & $0.0297$ & $0.5062$ & $0.5306$ & $0.0499$ & $0.0325$ & $0.5169$ & $0.5186$ & $0.0570$ & $0.0357$ & $0.5128$ & $0.5062$ \\
$3.00$ & $0.0194$ & $0.0203$ & $0.4449$ & $0.4724$ & $0.0365$ & $0.0219$ & $0.4600$ & $0.4605$ & $0.0426$ & $0.0256$ & $0.4548$ & $0.4485$ \\
$3.50$ & $0.0128$ & $0.0140$ & $0.3922$ & $0.4218$ & $0.0272$ & $0.0146$ & $0.4106$ & $0.4102$ & $0.0324$ & $0.0186$ & $0.4046$ & $0.3986$ \\
$4.00$ & $0.0082$ & $0.0098$ & $0.3465$ & $0.3777$ & $0.0205$ & $0.0096$ & $0.3675$ & $0.3663$ & $0.0249$ & $0.0136$ & $0.3610$ & $0.3554$ \\
\hline\hline
\end{tabular}
\end{table}

\begin{table}[H]
\centering
\caption{The same as Table~\ref{tab:ffPc} for the $\Pcs$ state.}
\label{tab:ffPcs}
\renewcommand{\arraystretch}{1.25}
\setlength{\tabcolsep}{4pt}
\small
\begin{tabular}{ccccccccccccc}
\hline\hline
 & \multicolumn{4}{c}{$J_1$} & \multicolumn{4}{c}{$J_3$} & \multicolumn{4}{c}{$J_M$} \\
\cmidrule(lr){2-5} \cmidrule(lr){6-9} \cmidrule(lr){10-13}
$Q^2$ (GeV$^2$) & $F_{u,d}$ & $F_s$ & $F_c$ & $F_{\bar c}$ & $F_{u,d}$ & $F_s$ & $F_c$ & $F_{\bar c}$ & $F_{u,d}$ & $F_s$ & $F_c$ & $F_{\bar c}$ \\
\hline
$1.00$ & $0.1168$ & $0.1314$ & $0.7493$ & $0.7710$ & $0.1197$ & $0.2066$ & $0.7461$ & $0.7514$ & $0.1014$ & $0.1612$ & $0.7864$ & $0.7567$ \\
$1.25$ & $0.0922$ & $0.1023$ & $0.7002$ & $0.7233$ & $0.0943$ & $0.1683$ & $0.6986$ & $0.7032$ & $0.0811$ & $0.1311$ & $0.7402$ & $0.7081$ \\
$1.50$ & $0.0741$ & $0.0806$ & $0.6550$ & $0.6792$ & $0.0755$ & $0.1393$ & $0.6549$ & $0.6587$ & $0.0659$ & $0.1084$ & $0.6974$ & $0.6635$ \\
$1.75$ & $0.0604$ & $0.0639$ & $0.6133$ & $0.6384$ & $0.0611$ & $0.1168$ & $0.6145$ & $0.6177$ & $0.0543$ & $0.0907$ & $0.6577$ & $0.6223$ \\
$2.00$ & $0.0498$ & $0.0510$ & $0.5747$ & $0.6007$ & $0.0499$ & $0.0988$ & $0.5771$ & $0.5797$ & $0.0451$ & $0.0767$ & $0.6209$ & $0.5843$ \\
$2.50$ & $0.0348$ & $0.0325$ & $0.5061$ & $0.5331$ & $0.0338$ & $0.0723$ & $0.5105$ & $0.5120$ & $0.0319$ & $0.0561$ & $0.5548$ & $0.5166$ \\
$3.00$ & $0.0249$ & $0.0204$ & $0.4470$ & $0.4746$ & $0.0233$ & $0.0541$ & $0.4531$ & $0.4536$ & $0.0230$ & $0.0420$ & $0.4973$ & $0.4584$ \\
$3.50$ & $0.0182$ & $0.0123$ & $0.3961$ & $0.4238$ & $0.0160$ & $0.0412$ & $0.4033$ & $0.4031$ & $0.0169$ & $0.0321$ & $0.4472$ & $0.4081$ \\
$4.00$ & $0.0136$ & $0.0067$ & $0.3518$ & $0.3795$ & $0.0110$ & $0.0317$ & $0.3601$ & $0.3591$ & $0.0126$ & $0.0248$ & $0.4033$ & $0.3644$ \\
\hline\hline
\end{tabular}
\end{table}

\twocolumngrid

\bibliographystyle{apsrev4-1}
\bibliography{LHCb_pentaquark_charge_radii}

\begin{thebibliography}{65}%
\makeatletter
\providecommand \@ifxundefined [1]{%
 \@ifx{#1\undefined}
}%
\providecommand \@ifnum [1]{%
 \ifnum #1\expandafter \@firstoftwo
 \else \expandafter \@secondoftwo
 \fi
}%
\providecommand \@ifx [1]{%
 \ifx #1\expandafter \@firstoftwo
 \else \expandafter \@secondoftwo
 \fi
}%
\providecommand \natexlab [1]{#1}%
\providecommand \enquote  [1]{``#1''}%
\providecommand \bibnamefont  [1]{#1}%
\providecommand \bibfnamefont [1]{#1}%
\providecommand \citenamefont [1]{#1}%
\providecommand \href@noop [0]{\@secondoftwo}%
\providecommand \href [0]{\begingroup \@sanitize@url \@href}%
\providecommand \@href[1]{\@@startlink{#1}\@@href}%
\providecommand \@@href[1]{\endgroup#1\@@endlink}%
\providecommand \@sanitize@url [0]{\catcode `\\12\catcode `\$12\catcode
  `\&12\catcode `\#12\catcode `\^12\catcode `\_12\catcode `\%12\relax}%
\providecommand \@@startlink[1]{}%
\providecommand \@@endlink[0]{}%
\providecommand \url  [0]{\begingroup\@sanitize@url \@url }%
\providecommand \@url [1]{\endgroup\@href {#1}{\urlprefix }}%
\providecommand \urlprefix  [0]{URL }%
\providecommand \Eprint [0]{\href }%
\providecommand \doibase [0]{http://dx.doi.org/}%
\providecommand \selectlanguage [0]{\@gobble}%
\providecommand \bibinfo  [0]{\@secondoftwo}%
\providecommand \bibfield  [0]{\@secondoftwo}%
\providecommand \translation [1]{[#1]}%
\providecommand \BibitemOpen [0]{}%
\providecommand \bibitemStop [0]{}%
\providecommand \bibitemNoStop [0]{.\EOS\space}%
\providecommand \EOS [0]{\spacefactor3000\relax}%
\providecommand \BibitemShut  [1]{\csname bibitem#1\endcsname}%
\let\auto@bib@innerbib\@empty
\bibitem [{\citenamefont {Choi}\ \emph {et~al.}(2003)\citenamefont {Choi} \emph
  {et~al.}}]{Belle:2003nnu}%
  \BibitemOpen
  \bibfield  {author} {\bibinfo {author} {\bibfnamefont {S.~K.}\ \bibnamefont
  {Choi}} \emph {et~al.} (\bibinfo {collaboration} {Belle}),\ }\href {\doibase
  10.1103/PhysRevLett.91.262001} {\bibfield  {journal} {\bibinfo  {journal}
  {Phys. Rev. Lett.}\ }\textbf {\bibinfo {volume} {91}},\ \bibinfo {pages}
  {262001} (\bibinfo {year} {2003})}\BibitemShut {NoStop}%
\bibitem [{\citenamefont {Aaij}\ \emph {et~al.}(2015)\citenamefont {Aaij} \emph
  {et~al.}}]{LHCb:2015yax}%
  \BibitemOpen
  \bibfield  {author} {\bibinfo {author} {\bibfnamefont {R.}~\bibnamefont
  {Aaij}} \emph {et~al.} (\bibinfo {collaboration} {LHCb}),\ }\href {\doibase
  10.1103/PhysRevLett.115.072001} {\bibfield  {journal} {\bibinfo  {journal}
  {Phys. Rev. Lett.}\ }\textbf {\bibinfo {volume} {115}},\ \bibinfo {pages}
  {072001} (\bibinfo {year} {2015})}\BibitemShut {NoStop}%
\bibitem [{\citenamefont {Aaij}\ \emph {et~al.}(2019)\citenamefont {Aaij} \emph
  {et~al.}}]{LHCb:2019kea}%
  \BibitemOpen
  \bibfield  {author} {\bibinfo {author} {\bibfnamefont {R.}~\bibnamefont
  {Aaij}} \emph {et~al.} (\bibinfo {collaboration} {LHCb}),\ }\href {\doibase
  10.1103/PhysRevLett.122.222001} {\bibfield  {journal} {\bibinfo  {journal}
  {Phys. Rev. Lett.}\ }\textbf {\bibinfo {volume} {122}},\ \bibinfo {pages}
  {222001} (\bibinfo {year} {2019})}\BibitemShut {NoStop}%
\bibitem [{\citenamefont {Aaij}\ \emph {et~al.}(2021)\citenamefont {Aaij} \emph
  {et~al.}}]{LHCb:2020jpq}%
  \BibitemOpen
  \bibfield  {author} {\bibinfo {author} {\bibfnamefont {R.}~\bibnamefont
  {Aaij}} \emph {et~al.} (\bibinfo {collaboration} {LHCb}),\ }\href {\doibase
  10.1016/j.scib.2021.02.030} {\bibfield  {journal} {\bibinfo  {journal} {Sci.
  Bull.}\ }\textbf {\bibinfo {volume} {66}},\ \bibinfo {pages} {1278} (\bibinfo
  {year} {2021})}\BibitemShut {NoStop}%
\bibitem [{\citenamefont {Aaij}\ \emph {et~al.}(2023)\citenamefont {Aaij} \emph
  {et~al.}}]{LHCb:2022ogu}%
  \BibitemOpen
  \bibfield  {author} {\bibinfo {author} {\bibfnamefont {R.}~\bibnamefont
  {Aaij}} \emph {et~al.} (\bibinfo {collaboration} {LHCb}),\ }\href {\doibase
  10.1103/PhysRevLett.131.031901} {\bibfield  {journal} {\bibinfo  {journal}
  {Phys. Rev. Lett.}\ }\textbf {\bibinfo {volume} {131}},\ \bibinfo {pages}
  {031901} (\bibinfo {year} {2023})}\BibitemShut {NoStop}%
\bibitem [{\citenamefont {Aaij}\ \emph {et~al.}(2022)\citenamefont {Aaij} \emph
  {et~al.}}]{LHCb:2021chn}%
  \BibitemOpen
  \bibfield  {author} {\bibinfo {author} {\bibfnamefont {R.}~\bibnamefont
  {Aaij}} \emph {et~al.} (\bibinfo {collaboration} {LHCb}),\ }\href {\doibase
  10.1103/PhysRevLett.128.062001} {\bibfield  {journal} {\bibinfo  {journal}
  {Phys. Rev. Lett.}\ }\textbf {\bibinfo {volume} {128}},\ \bibinfo {pages}
  {062001} (\bibinfo {year} {2022})}\BibitemShut {NoStop}%
\bibitem [{\citenamefont {Adachi}\ \emph {et~al.}(2025)\citenamefont {Adachi}
  \emph {et~al.}}]{Belle:2025pey}%
  \BibitemOpen
  \bibfield  {author} {\bibinfo {author} {\bibfnamefont {I.}~\bibnamefont
  {Adachi}} \emph {et~al.} (\bibinfo {collaboration} {Belle, Belle-II}),\
  }\href {\doibase 10.1103/pf8m-6j69} {\bibfield  {journal} {\bibinfo
  {journal} {Phys. Rev. Lett.}\ }\textbf {\bibinfo {volume} {135}},\ \bibinfo
  {pages} {041901} (\bibinfo {year} {2025})}\BibitemShut {NoStop}%
\bibitem [{\citenamefont {Nielsen}\ \emph {et~al.}(2010)\citenamefont
  {Nielsen}, \citenamefont {Navarra},\ and\ \citenamefont
  {Lee}}]{Nielsen:2009uh}%
  \BibitemOpen
  \bibfield  {author} {\bibinfo {author} {\bibfnamefont {M.}~\bibnamefont
  {Nielsen}}, \bibinfo {author} {\bibfnamefont {F.~S.}\ \bibnamefont
  {Navarra}}, \ and\ \bibinfo {author} {\bibfnamefont {S.~H.}\ \bibnamefont
  {Lee}},\ }\href {\doibase 10.1016/j.physrep.2010.07.005} {\bibfield
  {journal} {\bibinfo  {journal} {Phys. Rept.}\ }\textbf {\bibinfo {volume}
  {497}},\ \bibinfo {pages} {41} (\bibinfo {year} {2010})}\BibitemShut
  {NoStop}%
\bibitem [{\citenamefont {Esposito}\ \emph {et~al.}(2015)\citenamefont
  {Esposito}, \citenamefont {Guerrieri}, \citenamefont {Piccinini},
  \citenamefont {Pilloni},\ and\ \citenamefont {Polosa}}]{Esposito:2014rxa}%
  \BibitemOpen
  \bibfield  {author} {\bibinfo {author} {\bibfnamefont {A.}~\bibnamefont
  {Esposito}}, \bibinfo {author} {\bibfnamefont {A.~L.}\ \bibnamefont
  {Guerrieri}}, \bibinfo {author} {\bibfnamefont {F.}~\bibnamefont
  {Piccinini}}, \bibinfo {author} {\bibfnamefont {A.}~\bibnamefont {Pilloni}},
  \ and\ \bibinfo {author} {\bibfnamefont {A.~D.}\ \bibnamefont {Polosa}},\
  }\href {\doibase 10.1142/S0217751X15300021} {\bibfield  {journal} {\bibinfo
  {journal} {Int. J. Mod. Phys. A}\ }\textbf {\bibinfo {volume} {30}},\
  \bibinfo {pages} {1530002} (\bibinfo {year} {2015})}\BibitemShut {NoStop}%
\bibitem [{\citenamefont {Chen}\ \emph {et~al.}(2016)\citenamefont {Chen},
  \citenamefont {Chen}, \citenamefont {Liu},\ and\ \citenamefont
  {Zhu}}]{Chen:2016qju}%
  \BibitemOpen
  \bibfield  {author} {\bibinfo {author} {\bibfnamefont {H.-X.}\ \bibnamefont
  {Chen}}, \bibinfo {author} {\bibfnamefont {W.}~\bibnamefont {Chen}}, \bibinfo
  {author} {\bibfnamefont {X.}~\bibnamefont {Liu}}, \ and\ \bibinfo {author}
  {\bibfnamefont {S.-L.}\ \bibnamefont {Zhu}},\ }\href {\doibase
  10.1016/j.physrep.2016.05.004} {\bibfield  {journal} {\bibinfo  {journal}
  {Phys. Rept.}\ }\textbf {\bibinfo {volume} {639}},\ \bibinfo {pages} {1}
  (\bibinfo {year} {2016})}\BibitemShut {NoStop}%
\bibitem [{\citenamefont {Esposito}\ \emph {et~al.}(2017)\citenamefont
  {Esposito}, \citenamefont {Pilloni},\ and\ \citenamefont
  {Polosa}}]{Esposito:2016noz}%
  \BibitemOpen
  \bibfield  {author} {\bibinfo {author} {\bibfnamefont {A.}~\bibnamefont
  {Esposito}}, \bibinfo {author} {\bibfnamefont {A.}~\bibnamefont {Pilloni}}, \
  and\ \bibinfo {author} {\bibfnamefont {A.~D.}\ \bibnamefont {Polosa}},\
  }\href {\doibase 10.1016/j.physrep.2016.11.002} {\bibfield  {journal}
  {\bibinfo  {journal} {Phys. Rept.}\ }\textbf {\bibinfo {volume} {668}},\
  \bibinfo {pages} {1} (\bibinfo {year} {2017})}\BibitemShut {NoStop}%
\bibitem [{\citenamefont {Lebed}\ \emph {et~al.}(2017)\citenamefont {Lebed},
  \citenamefont {Mitchell},\ and\ \citenamefont {Swanson}}]{Lebed:2016hpi}%
  \BibitemOpen
  \bibfield  {author} {\bibinfo {author} {\bibfnamefont {R.~F.}\ \bibnamefont
  {Lebed}}, \bibinfo {author} {\bibfnamefont {R.~E.}\ \bibnamefont {Mitchell}},
  \ and\ \bibinfo {author} {\bibfnamefont {E.~S.}\ \bibnamefont {Swanson}},\
  }\href {\doibase 10.1016/j.ppnp.2016.11.003} {\bibfield  {journal} {\bibinfo
  {journal} {Prog. Part. Nucl. Phys.}\ }\textbf {\bibinfo {volume} {93}},\
  \bibinfo {pages} {143} (\bibinfo {year} {2017})}\BibitemShut {NoStop}%
\bibitem [{\citenamefont {Guo}\ \emph {et~al.}(2018)\citenamefont {Guo},
  \citenamefont {Hanhart}, \citenamefont {Mei{\ss}ner}, \citenamefont {Wang},
  \citenamefont {Zhao},\ and\ \citenamefont {Zou}}]{Guo:2017jvc}%
  \BibitemOpen
  \bibfield  {author} {\bibinfo {author} {\bibfnamefont {F.-K.}\ \bibnamefont
  {Guo}}, \bibinfo {author} {\bibfnamefont {C.}~\bibnamefont {Hanhart}},
  \bibinfo {author} {\bibfnamefont {U.-G.}\ \bibnamefont {Mei{\ss}ner}},
  \bibinfo {author} {\bibfnamefont {Q.}~\bibnamefont {Wang}}, \bibinfo {author}
  {\bibfnamefont {Q.}~\bibnamefont {Zhao}}, \ and\ \bibinfo {author}
  {\bibfnamefont {B.-S.}\ \bibnamefont {Zou}},\ }\href {\doibase
  10.1103/RevModPhys.90.015004} {\bibfield  {journal} {\bibinfo  {journal}
  {Rev. Mod. Phys.}\ }\textbf {\bibinfo {volume} {90}},\ \bibinfo {pages}
  {015004} (\bibinfo {year} {2018})},\ \bibinfo {note} {[Erratum: Rev.Mod.Phys.
  94, 029901 (2022)]}\BibitemShut {NoStop}%
\bibitem [{\citenamefont {Olsen}\ \emph {et~al.}(2018)\citenamefont {Olsen},
  \citenamefont {Skwarnicki},\ and\ \citenamefont {Zieminska}}]{Olsen:2017bmm}%
  \BibitemOpen
  \bibfield  {author} {\bibinfo {author} {\bibfnamefont {S.~L.}\ \bibnamefont
  {Olsen}}, \bibinfo {author} {\bibfnamefont {T.}~\bibnamefont {Skwarnicki}}, \
  and\ \bibinfo {author} {\bibfnamefont {D.}~\bibnamefont {Zieminska}},\ }\href
  {\doibase 10.1103/RevModPhys.90.015003} {\bibfield  {journal} {\bibinfo
  {journal} {Rev. Mod. Phys.}\ }\textbf {\bibinfo {volume} {90}},\ \bibinfo
  {pages} {015003} (\bibinfo {year} {2018})}\BibitemShut {NoStop}%
\bibitem [{\citenamefont {Ali}\ \emph {et~al.}(2017)\citenamefont {Ali},
  \citenamefont {Lange},\ and\ \citenamefont {Stone}}]{Ali:2017jda}%
  \BibitemOpen
  \bibfield  {author} {\bibinfo {author} {\bibfnamefont {A.}~\bibnamefont
  {Ali}}, \bibinfo {author} {\bibfnamefont {J.~S.}\ \bibnamefont {Lange}}, \
  and\ \bibinfo {author} {\bibfnamefont {S.}~\bibnamefont {Stone}},\ }\href
  {\doibase 10.1016/j.ppnp.2017.08.003} {\bibfield  {journal} {\bibinfo
  {journal} {Prog. Part. Nucl. Phys.}\ }\textbf {\bibinfo {volume} {97}},\
  \bibinfo {pages} {123} (\bibinfo {year} {2017})}\BibitemShut {NoStop}%
\bibitem [{\citenamefont {Liu}\ \emph {et~al.}(2019{\natexlab{a}})\citenamefont
  {Liu}, \citenamefont {Chen}, \citenamefont {Chen}, \citenamefont {Liu},\ and\
  \citenamefont {Zhu}}]{Liu:2019zoy}%
  \BibitemOpen
  \bibfield  {author} {\bibinfo {author} {\bibfnamefont {Y.-R.}\ \bibnamefont
  {Liu}}, \bibinfo {author} {\bibfnamefont {H.-X.}\ \bibnamefont {Chen}},
  \bibinfo {author} {\bibfnamefont {W.}~\bibnamefont {Chen}}, \bibinfo {author}
  {\bibfnamefont {X.}~\bibnamefont {Liu}}, \ and\ \bibinfo {author}
  {\bibfnamefont {S.-L.}\ \bibnamefont {Zhu}},\ }\href {\doibase
  10.1016/j.ppnp.2019.04.003} {\bibfield  {journal} {\bibinfo  {journal} {Prog.
  Part. Nucl. Phys.}\ }\textbf {\bibinfo {volume} {107}},\ \bibinfo {pages}
  {237} (\bibinfo {year} {2019}{\natexlab{a}})}\BibitemShut {NoStop}%
\bibitem [{\citenamefont {Brambilla}\ \emph {et~al.}(2020)\citenamefont
  {Brambilla}, \citenamefont {Eidelman}, \citenamefont {Hanhart}, \citenamefont
  {Nefediev}, \citenamefont {Shen}, \citenamefont {Thomas}, \citenamefont
  {Vairo},\ and\ \citenamefont {Yuan}}]{Brambilla:2019esw}%
  \BibitemOpen
  \bibfield  {author} {\bibinfo {author} {\bibfnamefont {N.}~\bibnamefont
  {Brambilla}}, \bibinfo {author} {\bibfnamefont {S.}~\bibnamefont {Eidelman}},
  \bibinfo {author} {\bibfnamefont {C.}~\bibnamefont {Hanhart}}, \bibinfo
  {author} {\bibfnamefont {A.}~\bibnamefont {Nefediev}}, \bibinfo {author}
  {\bibfnamefont {C.-P.}\ \bibnamefont {Shen}}, \bibinfo {author}
  {\bibfnamefont {C.~E.}\ \bibnamefont {Thomas}}, \bibinfo {author}
  {\bibfnamefont {A.}~\bibnamefont {Vairo}}, \ and\ \bibinfo {author}
  {\bibfnamefont {C.-Z.}\ \bibnamefont {Yuan}},\ }\href {\doibase
  10.1016/j.physrep.2020.05.001} {\bibfield  {journal} {\bibinfo  {journal}
  {Phys. Rept.}\ }\textbf {\bibinfo {volume} {873}},\ \bibinfo {pages} {1}
  (\bibinfo {year} {2020})}\BibitemShut {NoStop}%
\bibitem [{\citenamefont {Agaev}\ \emph {et~al.}(2020)\citenamefont {Agaev},
  \citenamefont {Azizi},\ and\ \citenamefont {Sundu}}]{Agaev:2020zad}%
  \BibitemOpen
  \bibfield  {author} {\bibinfo {author} {\bibfnamefont {S.}~\bibnamefont
  {Agaev}}, \bibinfo {author} {\bibfnamefont {K.}~\bibnamefont {Azizi}}, \ and\
  \bibinfo {author} {\bibfnamefont {H.}~\bibnamefont {Sundu}},\ }\href
  {\doibase 10.3906/fiz-2003-15} {\bibfield  {journal} {\bibinfo  {journal}
  {Turk. J. Phys.}\ }\textbf {\bibinfo {volume} {44}},\ \bibinfo {pages} {95}
  (\bibinfo {year} {2020})}\BibitemShut {NoStop}%
\bibitem [{\citenamefont {Yang}\ \emph {et~al.}(2020)\citenamefont {Yang},
  \citenamefont {Ping},\ and\ \citenamefont {Segovia}}]{Yang:2020atz}%
  \BibitemOpen
  \bibfield  {author} {\bibinfo {author} {\bibfnamefont {G.}~\bibnamefont
  {Yang}}, \bibinfo {author} {\bibfnamefont {J.}~\bibnamefont {Ping}}, \ and\
  \bibinfo {author} {\bibfnamefont {J.}~\bibnamefont {Segovia}},\ }\href
  {\doibase 10.3390/sym12111869} {\bibfield  {journal} {\bibinfo  {journal}
  {Symmetry}\ }\textbf {\bibinfo {volume} {12}},\ \bibinfo {pages} {1869}
  (\bibinfo {year} {2020})}\BibitemShut {NoStop}%
\bibitem [{\citenamefont {Dong}\ \emph
  {et~al.}(2021{\natexlab{a}})\citenamefont {Dong}, \citenamefont {Guo},\ and\
  \citenamefont {Zou}}]{Dong:2021juy}%
  \BibitemOpen
  \bibfield  {author} {\bibinfo {author} {\bibfnamefont {X.-K.}\ \bibnamefont
  {Dong}}, \bibinfo {author} {\bibfnamefont {F.-K.}\ \bibnamefont {Guo}}, \
  and\ \bibinfo {author} {\bibfnamefont {B.-S.}\ \bibnamefont {Zou}},\ }\href
  {\doibase 10.13725/j.cnki.pip.2021.02.001} {\bibfield  {journal} {\bibinfo
  {journal} {Progr. Phys.}\ }\textbf {\bibinfo {volume} {41}},\ \bibinfo
  {pages} {65} (\bibinfo {year} {2021}{\natexlab{a}})}\BibitemShut {NoStop}%
\bibitem [{\citenamefont {Dong}\ \emph
  {et~al.}(2021{\natexlab{b}})\citenamefont {Dong}, \citenamefont {Guo},\ and\
  \citenamefont {Zou}}]{Dong:2021bvy}%
  \BibitemOpen
  \bibfield  {author} {\bibinfo {author} {\bibfnamefont {X.-K.}\ \bibnamefont
  {Dong}}, \bibinfo {author} {\bibfnamefont {F.-K.}\ \bibnamefont {Guo}}, \
  and\ \bibinfo {author} {\bibfnamefont {B.-S.}\ \bibnamefont {Zou}},\ }\href
  {\doibase 10.1088/1572-9494/ac27a2} {\bibfield  {journal} {\bibinfo
  {journal} {Commun. Theor. Phys.}\ }\textbf {\bibinfo {volume} {73}},\
  \bibinfo {pages} {125201} (\bibinfo {year} {2021}{\natexlab{b}})}\BibitemShut
  {NoStop}%
\bibitem [{\citenamefont {Chen}\ \emph {et~al.}(2023)\citenamefont {Chen},
  \citenamefont {Chen}, \citenamefont {Liu}, \citenamefont {Liu},\ and\
  \citenamefont {Zhu}}]{Chen:2022asf}%
  \BibitemOpen
  \bibfield  {author} {\bibinfo {author} {\bibfnamefont {H.-X.}\ \bibnamefont
  {Chen}}, \bibinfo {author} {\bibfnamefont {W.}~\bibnamefont {Chen}}, \bibinfo
  {author} {\bibfnamefont {X.}~\bibnamefont {Liu}}, \bibinfo {author}
  {\bibfnamefont {Y.-R.}\ \bibnamefont {Liu}}, \ and\ \bibinfo {author}
  {\bibfnamefont {S.-L.}\ \bibnamefont {Zhu}},\ }\href {\doibase
  10.1088/1361-6633/aca3b6} {\bibfield  {journal} {\bibinfo  {journal} {Rept.
  Prog. Phys.}\ }\textbf {\bibinfo {volume} {86}},\ \bibinfo {pages} {026201}
  (\bibinfo {year} {2023})}\BibitemShut {NoStop}%
\bibitem [{\citenamefont {Meng}\ \emph {et~al.}(2023)\citenamefont {Meng},
  \citenamefont {Wang}, \citenamefont {Wang},\ and\ \citenamefont
  {Zhu}}]{Meng:2022ozq}%
  \BibitemOpen
  \bibfield  {author} {\bibinfo {author} {\bibfnamefont {L.}~\bibnamefont
  {Meng}}, \bibinfo {author} {\bibfnamefont {B.}~\bibnamefont {Wang}}, \bibinfo
  {author} {\bibfnamefont {G.-J.}\ \bibnamefont {Wang}}, \ and\ \bibinfo
  {author} {\bibfnamefont {S.-L.}\ \bibnamefont {Zhu}},\ }\href {\doibase
  10.1016/j.physrep.2023.04.003} {\bibfield  {journal} {\bibinfo  {journal}
  {Phys. Rept.}\ }\textbf {\bibinfo {volume} {1019}},\ \bibinfo {pages} {1}
  (\bibinfo {year} {2023})}\BibitemShut {NoStop}%
\bibitem [{\citenamefont {Liu}\ \emph {et~al.}(2025)\citenamefont {Liu},
  \citenamefont {Pan}, \citenamefont {Liu}, \citenamefont {Wu}, \citenamefont
  {Lu},\ and\ \citenamefont {Geng}}]{Liu:2024uxn}%
  \BibitemOpen
  \bibfield  {author} {\bibinfo {author} {\bibfnamefont {M.-Z.}\ \bibnamefont
  {Liu}}, \bibinfo {author} {\bibfnamefont {Y.-W.}\ \bibnamefont {Pan}},
  \bibinfo {author} {\bibfnamefont {Z.-W.}\ \bibnamefont {Liu}}, \bibinfo
  {author} {\bibfnamefont {T.-W.}\ \bibnamefont {Wu}}, \bibinfo {author}
  {\bibfnamefont {J.-X.}\ \bibnamefont {Lu}}, \ and\ \bibinfo {author}
  {\bibfnamefont {L.-S.}\ \bibnamefont {Geng}},\ }\href {\doibase
  10.1016/j.physrep.2024.12.001} {\bibfield  {journal} {\bibinfo  {journal}
  {Phys. Rept.}\ }\textbf {\bibinfo {volume} {1108}},\ \bibinfo {pages} {1}
  (\bibinfo {year} {2025})}\BibitemShut {NoStop}%
\bibitem [{\citenamefont {Wang}(2026{\natexlab{a}})}]{Wang:2025sic}%
  \BibitemOpen
  \bibfield  {author} {\bibinfo {author} {\bibfnamefont {Z.-G.}\ \bibnamefont
  {Wang}},\ }\href {\doibase 10.15302/frontphys.2026.016300} {\bibfield
  {journal} {\bibinfo  {journal} {Front. Phys. (Beijing)}\ }\textbf {\bibinfo
  {volume} {21}},\ \bibinfo {pages} {016300} (\bibinfo {year}
  {2026}{\natexlab{a}})}\BibitemShut {NoStop}%
\bibitem [{\citenamefont {Chen}\ \emph {et~al.}(2019)\citenamefont {Chen},
  \citenamefont {Sun}, \citenamefont {Liu},\ and\ \citenamefont
  {Zhu}}]{Chen:2019asm}%
  \BibitemOpen
  \bibfield  {author} {\bibinfo {author} {\bibfnamefont {R.}~\bibnamefont
  {Chen}}, \bibinfo {author} {\bibfnamefont {Z.-F.}\ \bibnamefont {Sun}},
  \bibinfo {author} {\bibfnamefont {X.}~\bibnamefont {Liu}}, \ and\ \bibinfo
  {author} {\bibfnamefont {S.-L.}\ \bibnamefont {Zhu}},\ }\href {\doibase
  10.1103/PhysRevD.100.011502} {\bibfield  {journal} {\bibinfo  {journal}
  {Phys. Rev. D}\ }\textbf {\bibinfo {volume} {100}},\ \bibinfo {pages}
  {011502} (\bibinfo {year} {2019})}\BibitemShut {NoStop}%
\bibitem [{\citenamefont {Liu}\ \emph {et~al.}(2019{\natexlab{b}})\citenamefont
  {Liu}, \citenamefont {Pan}, \citenamefont {Peng}, \citenamefont
  {S{\'a}nchez~S{\'a}nchez}, \citenamefont {Geng}, \citenamefont {Hosaka},\
  and\ \citenamefont {Pavon~Valderrama}}]{Liu:2019tjn}%
  \BibitemOpen
  \bibfield  {author} {\bibinfo {author} {\bibfnamefont {M.-Z.}\ \bibnamefont
  {Liu}}, \bibinfo {author} {\bibfnamefont {Y.-W.}\ \bibnamefont {Pan}},
  \bibinfo {author} {\bibfnamefont {F.-Z.}\ \bibnamefont {Peng}}, \bibinfo
  {author} {\bibfnamefont {M.}~\bibnamefont {S{\'a}nchez~S{\'a}nchez}},
  \bibinfo {author} {\bibfnamefont {L.-S.}\ \bibnamefont {Geng}}, \bibinfo
  {author} {\bibfnamefont {A.}~\bibnamefont {Hosaka}}, \ and\ \bibinfo {author}
  {\bibfnamefont {M.}~\bibnamefont {Pavon~Valderrama}},\ }\href {\doibase
  10.1103/PhysRevLett.122.242001} {\bibfield  {journal} {\bibinfo  {journal}
  {Phys. Rev. Lett.}\ }\textbf {\bibinfo {volume} {122}},\ \bibinfo {pages}
  {242001} (\bibinfo {year} {2019}{\natexlab{b}})}\BibitemShut {NoStop}%
\bibitem [{\citenamefont {He}(2019)}]{He:2019ify}%
  \BibitemOpen
  \bibfield  {author} {\bibinfo {author} {\bibfnamefont {J.}~\bibnamefont
  {He}},\ }\href {\doibase 10.1140/epjc/s10052-019-6906-1} {\bibfield
  {journal} {\bibinfo  {journal} {Eur. Phys. J. C}\ }\textbf {\bibinfo {volume}
  {79}},\ \bibinfo {pages} {393} (\bibinfo {year} {2019})}\BibitemShut
  {NoStop}%
\bibitem [{\citenamefont {Xiao}\ \emph {et~al.}(2019)\citenamefont {Xiao},
  \citenamefont {Nieves},\ and\ \citenamefont {Oset}}]{Xiao:2019aya}%
  \BibitemOpen
  \bibfield  {author} {\bibinfo {author} {\bibfnamefont {C.~W.}\ \bibnamefont
  {Xiao}}, \bibinfo {author} {\bibfnamefont {J.}~\bibnamefont {Nieves}}, \ and\
  \bibinfo {author} {\bibfnamefont {E.}~\bibnamefont {Oset}},\ }\href {\doibase
  10.1103/PhysRevD.100.014021} {\bibfield  {journal} {\bibinfo  {journal}
  {Phys. Rev. D}\ }\textbf {\bibinfo {volume} {100}},\ \bibinfo {pages}
  {014021} (\bibinfo {year} {2019})}\BibitemShut {NoStop}%
\bibitem [{\citenamefont {Meng}\ \emph {et~al.}(2019)\citenamefont {Meng},
  \citenamefont {Wang}, \citenamefont {Wang},\ and\ \citenamefont
  {Zhu}}]{Meng:2019ilv}%
  \BibitemOpen
  \bibfield  {author} {\bibinfo {author} {\bibfnamefont {L.}~\bibnamefont
  {Meng}}, \bibinfo {author} {\bibfnamefont {B.}~\bibnamefont {Wang}}, \bibinfo
  {author} {\bibfnamefont {G.-J.}\ \bibnamefont {Wang}}, \ and\ \bibinfo
  {author} {\bibfnamefont {S.-L.}\ \bibnamefont {Zhu}},\ }\href {\doibase
  10.1103/PhysRevD.100.014031} {\bibfield  {journal} {\bibinfo  {journal}
  {Phys. Rev. D}\ }\textbf {\bibinfo {volume} {100}},\ \bibinfo {pages}
  {014031} (\bibinfo {year} {2019})}\BibitemShut {NoStop}%
\bibitem [{\citenamefont {Ali}\ and\ \citenamefont
  {Parkhomenko}(2019)}]{Ali:2019npk}%
  \BibitemOpen
  \bibfield  {author} {\bibinfo {author} {\bibfnamefont {A.}~\bibnamefont
  {Ali}}\ and\ \bibinfo {author} {\bibfnamefont {A.~Y.}\ \bibnamefont
  {Parkhomenko}},\ }\href {\doibase 10.1016/j.physletb.2019.05.002} {\bibfield
  {journal} {\bibinfo  {journal} {Phys. Lett. B}\ }\textbf {\bibinfo {volume}
  {793}},\ \bibinfo {pages} {365} (\bibinfo {year} {2019})}\BibitemShut
  {NoStop}%
\bibitem [{\citenamefont {Wang}(2020)}]{Wang:2019got}%
  \BibitemOpen
  \bibfield  {author} {\bibinfo {author} {\bibfnamefont {Z.-G.}\ \bibnamefont
  {Wang}},\ }\href {\doibase 10.1142/S0217751X20500037} {\bibfield  {journal}
  {\bibinfo  {journal} {Int. J. Mod. Phys. A}\ }\textbf {\bibinfo {volume}
  {35}},\ \bibinfo {pages} {2050003} (\bibinfo {year} {2020})}\BibitemShut
  {NoStop}%
\bibitem [{\citenamefont {Azizi}\ \emph {et~al.}(2021)\citenamefont {Azizi},
  \citenamefont {Sarac},\ and\ \citenamefont {Sundu}}]{Azizi:2020ogm}%
  \BibitemOpen
  \bibfield  {author} {\bibinfo {author} {\bibfnamefont {K.}~\bibnamefont
  {Azizi}}, \bibinfo {author} {\bibfnamefont {Y.}~\bibnamefont {Sarac}}, \ and\
  \bibinfo {author} {\bibfnamefont {H.}~\bibnamefont {Sundu}},\ }\href
  {\doibase 10.1088/1674-1137/abe8ce} {\bibfield  {journal} {\bibinfo
  {journal} {Chin. Phys. C}\ }\textbf {\bibinfo {volume} {45}},\ \bibinfo
  {pages} {053103} (\bibinfo {year} {2021})}\BibitemShut {NoStop}%
\bibitem [{\citenamefont {Wang}(2026{\natexlab{b}})}]{Wang:2025qtm}%
  \BibitemOpen
  \bibfield  {author} {\bibinfo {author} {\bibfnamefont {Z.-G.}\ \bibnamefont
  {Wang}},\ }\href {\doibase 10.1140/epjc/s10052-026-15446-0} {\bibfield
  {journal} {\bibinfo  {journal} {Eur. Phys. J. C}\ }\textbf {\bibinfo {volume}
  {86}},\ \bibinfo {pages} {209} (\bibinfo {year}
  {2026}{\natexlab{b}})}\BibitemShut {NoStop}%
\bibitem [{\citenamefont {Wang}\ and\ \citenamefont
  {Liu}(2022)}]{Wang:2022mxy}%
  \BibitemOpen
  \bibfield  {author} {\bibinfo {author} {\bibfnamefont {F.-L.}\ \bibnamefont
  {Wang}}\ and\ \bibinfo {author} {\bibfnamefont {X.}~\bibnamefont {Liu}},\
  }\href {\doibase 10.1016/j.physletb.2022.137583} {\bibfield  {journal}
  {\bibinfo  {journal} {Phys. Lett. B}\ }\textbf {\bibinfo {volume} {835}},\
  \bibinfo {pages} {137583} (\bibinfo {year} {2022})}\BibitemShut {NoStop}%
\bibitem [{\citenamefont {Yan}\ \emph {et~al.}(2023)\citenamefont {Yan},
  \citenamefont {Peng}, \citenamefont {S{\'a}nchez~S{\'a}nchez},\ and\
  \citenamefont {Pavon~Valderrama}}]{Yan:2022wuz}%
  \BibitemOpen
  \bibfield  {author} {\bibinfo {author} {\bibfnamefont {M.-J.}\ \bibnamefont
  {Yan}}, \bibinfo {author} {\bibfnamefont {F.-Z.}\ \bibnamefont {Peng}},
  \bibinfo {author} {\bibfnamefont {M.}~\bibnamefont
  {S{\'a}nchez~S{\'a}nchez}}, \ and\ \bibinfo {author} {\bibfnamefont
  {M.}~\bibnamefont {Pavon~Valderrama}},\ }\href {\doibase
  10.1103/PhysRevD.107.074025} {\bibfield  {journal} {\bibinfo  {journal}
  {Phys. Rev. D}\ }\textbf {\bibinfo {volume} {107}},\ \bibinfo {pages}
  {074025} (\bibinfo {year} {2023})}\BibitemShut {NoStop}%
\bibitem [{\citenamefont {Wang}\ and\ \citenamefont
  {Wang}(2023)}]{Wang:2022neq}%
  \BibitemOpen
  \bibfield  {author} {\bibinfo {author} {\bibfnamefont {X.-W.}\ \bibnamefont
  {Wang}}\ and\ \bibinfo {author} {\bibfnamefont {Z.-G.}\ \bibnamefont
  {Wang}},\ }\href {\doibase 10.1088/1674-1137/ac9aab} {\bibfield  {journal}
  {\bibinfo  {journal} {Chin. Phys. C}\ }\textbf {\bibinfo {volume} {47}},\
  \bibinfo {pages} {013109} (\bibinfo {year} {2023})}\BibitemShut {NoStop}%
\bibitem [{\citenamefont {Wang}\ and\ \citenamefont
  {Xin}(2026)}]{Wang:2025fqh}%
  \BibitemOpen
  \bibfield  {author} {\bibinfo {author} {\bibfnamefont {Z.-G.}\ \bibnamefont
  {Wang}}\ and\ \bibinfo {author} {\bibfnamefont {Q.}~\bibnamefont {Xin}},\
  }\href {\doibase 10.1140/epjc/s10052-026-15680-6} {\bibfield  {journal}
  {\bibinfo  {journal} {Eur. Phys. J. C}\ }\textbf {\bibinfo {volume} {86}},\
  \bibinfo {pages} {472} (\bibinfo {year} {2026})}\BibitemShut {NoStop}%
\bibitem [{\citenamefont {Wang}\ \emph {et~al.}(2016)\citenamefont {Wang},
  \citenamefont {Chen}, \citenamefont {Ma}, \citenamefont {Liu},\ and\
  \citenamefont {Zhu}}]{Wang:2016dzu}%
  \BibitemOpen
  \bibfield  {author} {\bibinfo {author} {\bibfnamefont {G.-J.}\ \bibnamefont
  {Wang}}, \bibinfo {author} {\bibfnamefont {R.}~\bibnamefont {Chen}}, \bibinfo
  {author} {\bibfnamefont {L.}~\bibnamefont {Ma}}, \bibinfo {author}
  {\bibfnamefont {X.}~\bibnamefont {Liu}}, \ and\ \bibinfo {author}
  {\bibfnamefont {S.-L.}\ \bibnamefont {Zhu}},\ }\href {\doibase
  10.1103/PhysRevD.94.094018} {\bibfield  {journal} {\bibinfo  {journal} {Phys.
  Rev. D}\ }\textbf {\bibinfo {volume} {94}},\ \bibinfo {pages} {094018}
  (\bibinfo {year} {2016})}\BibitemShut {NoStop}%
\bibitem [{\citenamefont {Ortiz-Pacheco}\ \emph {et~al.}(2019)\citenamefont
  {Ortiz-Pacheco}, \citenamefont {Bijker},\ and\ \citenamefont
  {Fern{\'a}ndez-Ram{\'\i}rez}}]{Ortiz-Pacheco:2018ccl}%
  \BibitemOpen
  \bibfield  {author} {\bibinfo {author} {\bibfnamefont {E.}~\bibnamefont
  {Ortiz-Pacheco}}, \bibinfo {author} {\bibfnamefont {R.}~\bibnamefont
  {Bijker}}, \ and\ \bibinfo {author} {\bibfnamefont {C.}~\bibnamefont
  {Fern{\'a}ndez-Ram{\'\i}rez}},\ }\href {\doibase 10.1088/1361-6471/ab096d}
  {\bibfield  {journal} {\bibinfo  {journal} {J. Phys. G}\ }\textbf {\bibinfo
  {volume} {46}},\ \bibinfo {pages} {065104} (\bibinfo {year}
  {2019})}\BibitemShut {NoStop}%
\bibitem [{\citenamefont {Xu}\ \emph {et~al.}(2021)\citenamefont {Xu},
  \citenamefont {Liu},\ and\ \citenamefont {Huang}}]{Xu:2020flp}%
  \BibitemOpen
  \bibfield  {author} {\bibinfo {author} {\bibfnamefont {Y.-J.}\ \bibnamefont
  {Xu}}, \bibinfo {author} {\bibfnamefont {Y.-L.}\ \bibnamefont {Liu}}, \ and\
  \bibinfo {author} {\bibfnamefont {M.-Q.}\ \bibnamefont {Huang}},\ }\href
  {\doibase 10.1140/epjc/s10052-021-09211-8} {\bibfield  {journal} {\bibinfo
  {journal} {Eur. Phys. J. C}\ }\textbf {\bibinfo {volume} {81}},\ \bibinfo
  {pages} {421} (\bibinfo {year} {2021})}\BibitemShut {NoStop}%
\bibitem [{\citenamefont {Li}\ \emph {et~al.}(2021)\citenamefont {Li},
  \citenamefont {Liu}, \citenamefont {Sun},\ and\ \citenamefont
  {Chen}}]{Li:2021ryu}%
  \BibitemOpen
  \bibfield  {author} {\bibinfo {author} {\bibfnamefont {M.-W.}\ \bibnamefont
  {Li}}, \bibinfo {author} {\bibfnamefont {Z.-W.}\ \bibnamefont {Liu}},
  \bibinfo {author} {\bibfnamefont {Z.-F.}\ \bibnamefont {Sun}}, \ and\
  \bibinfo {author} {\bibfnamefont {R.}~\bibnamefont {Chen}},\ }\href {\doibase
  10.1103/PhysRevD.104.054016} {\bibfield  {journal} {\bibinfo  {journal}
  {Phys. Rev. D}\ }\textbf {\bibinfo {volume} {104}},\ \bibinfo {pages}
  {054016} (\bibinfo {year} {2021})}\BibitemShut {NoStop}%
\bibitem [{\citenamefont {Gao}\ and\ \citenamefont {Li}(2022)}]{Gao:2021hmv}%
  \BibitemOpen
  \bibfield  {author} {\bibinfo {author} {\bibfnamefont {F.}~\bibnamefont
  {Gao}}\ and\ \bibinfo {author} {\bibfnamefont {H.-S.}\ \bibnamefont {Li}},\
  }\href {\doibase 10.1088/1674-1137/ac8651} {\bibfield  {journal} {\bibinfo
  {journal} {Chin. Phys. C}\ }\textbf {\bibinfo {volume} {46}},\ \bibinfo
  {pages} {123111} (\bibinfo {year} {2022})}\BibitemShut {NoStop}%
\bibitem [{\citenamefont {{\"O}zdem}(2023)}]{Ozdem:2022kei}%
  \BibitemOpen
  \bibfield  {author} {\bibinfo {author} {\bibfnamefont {U.}~\bibnamefont
  {{\"O}zdem}},\ }\href {\doibase 10.1016/j.physletb.2022.137635} {\bibfield
  {journal} {\bibinfo  {journal} {Phys. Lett. B}\ }\textbf {\bibinfo {volume}
  {836}},\ \bibinfo {pages} {137635} (\bibinfo {year} {2023})}\BibitemShut
  {NoStop}%
\bibitem [{\citenamefont {Wang}\ \emph {et~al.}(2022)\citenamefont {Wang},
  \citenamefont {Zhou}, \citenamefont {Liu},\ and\ \citenamefont
  {Liu}}]{Wang:2022tib}%
  \BibitemOpen
  \bibfield  {author} {\bibinfo {author} {\bibfnamefont {F.-L.}\ \bibnamefont
  {Wang}}, \bibinfo {author} {\bibfnamefont {H.-Y.}\ \bibnamefont {Zhou}},
  \bibinfo {author} {\bibfnamefont {Z.-W.}\ \bibnamefont {Liu}}, \ and\
  \bibinfo {author} {\bibfnamefont {X.}~\bibnamefont {Liu}},\ }\href {\doibase
  10.1103/PhysRevD.106.054020} {\bibfield  {journal} {\bibinfo  {journal}
  {Phys. Rev. D}\ }\textbf {\bibinfo {volume} {106}},\ \bibinfo {pages}
  {054020} (\bibinfo {year} {2022})}\BibitemShut {NoStop}%
\bibitem [{\citenamefont {Wang}\ \emph {et~al.}(2023)\citenamefont {Wang},
  \citenamefont {Luo}, \citenamefont {Zhou}, \citenamefont {Liu},\ and\
  \citenamefont {Liu}}]{Wang:2022nqs}%
  \BibitemOpen
  \bibfield  {author} {\bibinfo {author} {\bibfnamefont {F.-L.}\ \bibnamefont
  {Wang}}, \bibinfo {author} {\bibfnamefont {S.-Q.}\ \bibnamefont {Luo}},
  \bibinfo {author} {\bibfnamefont {H.-Y.}\ \bibnamefont {Zhou}}, \bibinfo
  {author} {\bibfnamefont {Z.-W.}\ \bibnamefont {Liu}}, \ and\ \bibinfo
  {author} {\bibfnamefont {X.}~\bibnamefont {Liu}},\ }\href {\doibase
  10.1103/PhysRevD.108.034006} {\bibfield  {journal} {\bibinfo  {journal}
  {Phys. Rev. D}\ }\textbf {\bibinfo {volume} {108}},\ \bibinfo {pages}
  {034006} (\bibinfo {year} {2023})}\BibitemShut {NoStop}%
\bibitem [{\citenamefont {Guo}\ and\ \citenamefont {Li}(2024)}]{Guo:2023fih}%
  \BibitemOpen
  \bibfield  {author} {\bibinfo {author} {\bibfnamefont {F.}~\bibnamefont
  {Guo}}\ and\ \bibinfo {author} {\bibfnamefont {H.-S.}\ \bibnamefont {Li}},\
  }\href {\doibase 10.1140/epjc/s10052-024-12699-5} {\bibfield  {journal}
  {\bibinfo  {journal} {Eur. Phys. J. C}\ }\textbf {\bibinfo {volume} {84}},\
  \bibinfo {pages} {392} (\bibinfo {year} {2024})}\BibitemShut {NoStop}%
\bibitem [{\citenamefont {Wang}\ and\ \citenamefont
  {Liu}(2023)}]{Wang:2023iox}%
  \BibitemOpen
  \bibfield  {author} {\bibinfo {author} {\bibfnamefont {F.-L.}\ \bibnamefont
  {Wang}}\ and\ \bibinfo {author} {\bibfnamefont {X.}~\bibnamefont {Liu}},\
  }\href {\doibase 10.1103/PhysRevD.108.054028} {\bibfield  {journal} {\bibinfo
   {journal} {Phys. Rev. D}\ }\textbf {\bibinfo {volume} {108}},\ \bibinfo
  {pages} {054028} (\bibinfo {year} {2023})}\BibitemShut {NoStop}%
\bibitem [{\citenamefont {{\"O}zdem}(2024)}]{Ozdem:2024jty}%
  \BibitemOpen
  \bibfield  {author} {\bibinfo {author} {\bibfnamefont {U.}~\bibnamefont
  {{\"O}zdem}},\ }\href {\doibase 10.1140/epjc/s10052-024-13124-7} {\bibfield
  {journal} {\bibinfo  {journal} {Eur. Phys. J. C}\ }\textbf {\bibinfo {volume}
  {84}},\ \bibinfo {pages} {769} (\bibinfo {year} {2024})}\BibitemShut
  {NoStop}%
\bibitem [{\citenamefont {Li}\ \emph {et~al.}(2024)\citenamefont {Li},
  \citenamefont {Guo}, \citenamefont {Lei},\ and\ \citenamefont
  {Gao}}]{Li:2024wxr}%
  \BibitemOpen
  \bibfield  {author} {\bibinfo {author} {\bibfnamefont {H.-S.}\ \bibnamefont
  {Li}}, \bibinfo {author} {\bibfnamefont {F.}~\bibnamefont {Guo}}, \bibinfo
  {author} {\bibfnamefont {Y.-D.}\ \bibnamefont {Lei}}, \ and\ \bibinfo
  {author} {\bibfnamefont {F.}~\bibnamefont {Gao}},\ }\href {\doibase
  10.1103/PhysRevD.109.094027} {\bibfield  {journal} {\bibinfo  {journal}
  {Phys. Rev. D}\ }\textbf {\bibinfo {volume} {109}},\ \bibinfo {pages}
  {094027} (\bibinfo {year} {2024})}\BibitemShut {NoStop}%
\bibitem [{\citenamefont {Li}(2024)}]{Li:2024jlq}%
  \BibitemOpen
  \bibfield  {author} {\bibinfo {author} {\bibfnamefont {H.-S.}\ \bibnamefont
  {Li}},\ }\href {\doibase 10.1103/PhysRevD.109.114039} {\bibfield  {journal}
  {\bibinfo  {journal} {Phys. Rev. D}\ }\textbf {\bibinfo {volume} {109}},\
  \bibinfo {pages} {114039} (\bibinfo {year} {2024})}\BibitemShut {NoStop}%
\bibitem [{\citenamefont {Mutuk}(2025)}]{Mutuk:2024ach}%
  \BibitemOpen
  \bibfield  {author} {\bibinfo {author} {\bibfnamefont {H.}~\bibnamefont
  {Mutuk}},\ }\href {\doibase 10.1016/j.cjph.2025.07.030} {\bibfield  {journal}
  {\bibinfo  {journal} {Chin. J. Phys.}\ }\textbf {\bibinfo {volume} {97}},\
  \bibinfo {pages} {1406} (\bibinfo {year} {2025})}\BibitemShut {NoStop}%
\bibitem [{\citenamefont {{\"O}zdem}(2025)}]{Ozdem:2025fks}%
  \BibitemOpen
  \bibfield  {author} {\bibinfo {author} {\bibfnamefont {U.}~\bibnamefont
  {{\"O}zdem}},\ }\href {\doibase 10.1140/epjc/s10052-025-14439-9} {\bibfield
  {journal} {\bibinfo  {journal} {Eur. Phys. J. C}\ }\textbf {\bibinfo {volume}
  {85}},\ \bibinfo {pages} {704} (\bibinfo {year} {2025})}\BibitemShut
  {NoStop}%
\bibitem [{\citenamefont {{\"O}zdem}(2026{\natexlab{a}})}]{Ozdem:2026gmn}%
  \BibitemOpen
  \bibfield  {author} {\bibinfo {author} {\bibfnamefont {U.}~\bibnamefont
  {{\"O}zdem}},\ }\href {\doibase 10.1140/epjc/s10052-026-15591-6} {\bibfield
  {journal} {\bibinfo  {journal} {Eur. Phys. J. C}\ }\textbf {\bibinfo {volume}
  {86}},\ \bibinfo {pages} {359} (\bibinfo {year}
  {2026}{\natexlab{a}})}\BibitemShut {NoStop}%
\bibitem [{\citenamefont {{\"O}zdem}(2026{\natexlab{b}})}]{Ozdem:2026obf}%
  \BibitemOpen
  \bibfield  {author} {\bibinfo {author} {\bibfnamefont {U.}~\bibnamefont
  {{\"O}zdem}},\ }\href {\doibase 10.1103/8p4m-zbpb} {\bibfield  {journal}
  {\bibinfo  {journal} {Phys. Rev. D}\ }\textbf {\bibinfo {volume} {114}},\
  \bibinfo {pages} {014050} (\bibinfo {year} {2026}{\natexlab{b}})}\BibitemShut
  {NoStop}%
\bibitem [{\citenamefont {Ponkhuha}\ \emph {et~al.}(2026)\citenamefont
  {Ponkhuha}, \citenamefont {Suntharawirat},\ and\ \citenamefont
  {Samart}}]{Ponkhuha:2026pmk}%
  \BibitemOpen
  \bibfield  {author} {\bibinfo {author} {\bibfnamefont {N.}~\bibnamefont
  {Ponkhuha}}, \bibinfo {author} {\bibfnamefont {R.}~\bibnamefont
  {Suntharawirat}}, \ and\ \bibinfo {author} {\bibfnamefont {D.}~\bibnamefont
  {Samart}},\ }\href@noop {} {\  (\bibinfo {year} {2026})},\ \Eprint
  {http://arxiv.org/abs/2611.23146} {arXiv:2611.23146 [hep-ph]} \BibitemShut
  {NoStop}%
\bibitem [{\citenamefont {Shifman}\ \emph
  {et~al.}(1979{\natexlab{a}})\citenamefont {Shifman}, \citenamefont
  {Vainshtein},\ and\ \citenamefont {Zakharov}}]{Shifman:1978bx}%
  \BibitemOpen
  \bibfield  {author} {\bibinfo {author} {\bibfnamefont {M.~A.}\ \bibnamefont
  {Shifman}}, \bibinfo {author} {\bibfnamefont {A.~I.}\ \bibnamefont
  {Vainshtein}}, \ and\ \bibinfo {author} {\bibfnamefont {V.~I.}\ \bibnamefont
  {Zakharov}},\ }\href {\doibase 10.1016/0550-3213(79)90022-1} {\bibfield
  {journal} {\bibinfo  {journal} {Nucl. Phys. B}\ }\textbf {\bibinfo {volume}
  {147}},\ \bibinfo {pages} {385} (\bibinfo {year}
  {1979}{\natexlab{a}})}\BibitemShut {NoStop}%
\bibitem [{\citenamefont {Shifman}\ \emph
  {et~al.}(1979{\natexlab{b}})\citenamefont {Shifman}, \citenamefont
  {Vainshtein},\ and\ \citenamefont {Zakharov}}]{Shifman:1978by}%
  \BibitemOpen
  \bibfield  {author} {\bibinfo {author} {\bibfnamefont {M.~A.}\ \bibnamefont
  {Shifman}}, \bibinfo {author} {\bibfnamefont {A.~I.}\ \bibnamefont
  {Vainshtein}}, \ and\ \bibinfo {author} {\bibfnamefont {V.~I.}\ \bibnamefont
  {Zakharov}},\ }\href {\doibase 10.1016/0550-3213(79)90023-3} {\bibfield
  {journal} {\bibinfo  {journal} {Nucl. Phys. B}\ }\textbf {\bibinfo {volume}
  {147}},\ \bibinfo {pages} {448} (\bibinfo {year}
  {1979}{\natexlab{b}})}\BibitemShut {NoStop}%
\bibitem [{\citenamefont {Ioffe}\ and\ \citenamefont
  {Smilga}(1982)}]{Ioffe:1982ia}%
  \BibitemOpen
  \bibfield  {author} {\bibinfo {author} {\bibfnamefont {B.~L.}\ \bibnamefont
  {Ioffe}}\ and\ \bibinfo {author} {\bibfnamefont {A.~V.}\ \bibnamefont
  {Smilga}},\ }\href {\doibase 10.1016/0370-2693(82)90361-6} {\bibfield
  {journal} {\bibinfo  {journal} {Phys. Lett. B}\ }\textbf {\bibinfo {volume}
  {114}},\ \bibinfo {pages} {353} (\bibinfo {year} {1982})}\BibitemShut
  {NoStop}%
\bibitem [{\citenamefont {Nesterenko}\ and\ \citenamefont
  {Radyushkin}(1982)}]{Nesterenko:1982gc}%
  \BibitemOpen
  \bibfield  {author} {\bibinfo {author} {\bibfnamefont {V.~A.}\ \bibnamefont
  {Nesterenko}}\ and\ \bibinfo {author} {\bibfnamefont {A.~V.}\ \bibnamefont
  {Radyushkin}},\ }\href {\doibase 10.1016/0370-2693(82)90528-7} {\bibfield
  {journal} {\bibinfo  {journal} {Phys. Lett. B}\ }\textbf {\bibinfo {volume}
  {115}},\ \bibinfo {pages} {410} (\bibinfo {year} {1982})}\BibitemShut
  {NoStop}%
\bibitem [{\citenamefont {Ioffe}\ and\ \citenamefont
  {Smilga}(1983)}]{Ioffe:1982qb}%
  \BibitemOpen
  \bibfield  {author} {\bibinfo {author} {\bibfnamefont {B.~L.}\ \bibnamefont
  {Ioffe}}\ and\ \bibinfo {author} {\bibfnamefont {A.~V.}\ \bibnamefont
  {Smilga}},\ }\href {\doibase 10.1016/0550-3213(83)90291-2} {\bibfield
  {journal} {\bibinfo  {journal} {Nucl. Phys. B}\ }\textbf {\bibinfo {volume}
  {216}},\ \bibinfo {pages} {373} (\bibinfo {year} {1983})}\BibitemShut
  {NoStop}%
\bibitem [{\citenamefont {Jido}\ \emph {et~al.}(1996)\citenamefont {Jido},
  \citenamefont {Kodama},\ and\ \citenamefont {Oka}}]{Jido:1996ia}%
  \BibitemOpen
  \bibfield  {author} {\bibinfo {author} {\bibfnamefont {D.}~\bibnamefont
  {Jido}}, \bibinfo {author} {\bibfnamefont {N.}~\bibnamefont {Kodama}}, \ and\
  \bibinfo {author} {\bibfnamefont {M.}~\bibnamefont {Oka}},\ }\href {\doibase
  10.1103/PhysRevD.54.4532} {\bibfield  {journal} {\bibinfo  {journal} {Phys.
  Rev. D}\ }\textbf {\bibinfo {volume} {54}},\ \bibinfo {pages} {4532}
  (\bibinfo {year} {1996})}\BibitemShut {NoStop}%
\bibitem [{\citenamefont {Navas}\ \emph {et~al.}(2024)\citenamefont {Navas}
  \emph {et~al.}}]{ParticleDataGroup:2024cfk}%
  \BibitemOpen
  \bibfield  {author} {\bibinfo {author} {\bibfnamefont {S.}~\bibnamefont
  {Navas}} \emph {et~al.} (\bibinfo {collaboration} {Particle Data Group}),\
  }\href {\doibase 10.1103/PhysRevD.110.030001} {\bibfield  {journal} {\bibinfo
   {journal} {Phys. Rev. D}\ }\textbf {\bibinfo {volume} {110}},\ \bibinfo
  {pages} {030001} (\bibinfo {year} {2024})}\BibitemShut {NoStop}%
\bibitem [{\citenamefont {Ioffe}(2006)}]{Ioffe:2005ym}%
  \BibitemOpen
  \bibfield  {author} {\bibinfo {author} {\bibfnamefont {B.~L.}\ \bibnamefont
  {Ioffe}},\ }\href {\doibase 10.1016/j.ppnp.2005.05.001} {\bibfield  {journal}
  {\bibinfo  {journal} {Prog. Part. Nucl. Phys.}\ }\textbf {\bibinfo {volume}
  {56}},\ \bibinfo {pages} {232} (\bibinfo {year} {2006})}\BibitemShut
  {NoStop}%
\bibitem [{\citenamefont {Narison}(2018)}]{Narison:2018nbv}%
  \BibitemOpen
  \bibfield  {author} {\bibinfo {author} {\bibfnamefont {S.}~\bibnamefont
  {Narison}},\ }\href {\doibase 10.1016/j.nuclphysbps.2018.12.026} {\bibfield
  {journal} {\bibinfo  {journal} {Nucl. Part. Phys. Proc.}\ }\textbf {\bibinfo
  {volume} {300-302}},\ \bibinfo {pages} {153} (\bibinfo {year}
  {2018})}\BibitemShut {NoStop}%
\end{thebibliography}%

\end{document}